\documentclass[aps,pre,reprint,floatfix,nofootinbib]{revtex4-2}
\usepackage{array}[=2016-10-06]
\usepackage{graphicx,amsmath,amssymb,booktabs,needspace}
\usepackage[colorlinks=true,allcolors=blue]{hyperref}
\usepackage[capitalize]{cleveref}
\newcommand{\dd}{\mathrm{d}}
\newcommand{\Loss}{\mathcal L}
\newcommand{\shape}{\mathrm{BI}}
\newcommand{\DeltaC}{\texttt{delta}}
\newcommand{\Mono}{\texttt{monophasic}}
\newcommand{\Bi}{\texttt{biphasic}}
\def\findingheading#1.#2\relax{\textbf{#1.}#2}
\newcommand{\finding}[2]{\par\Needspace{6\baselineskip}\smallskip\noindent\textit{\findingheading#1\relax} #2\par}
\begin{document}

\title{Homeostatic control strategies under biophysical constraints}
\author{Ga\v{s}per Tka\v{c}ik}
\email{gtkacik@ist.ac.at}
\affiliation{Institute of Science and Technology Austria, AT-3400 Klosterneuburg, Austria}
\affiliation{Tokyo College, University of Tokyo, Bunkyo-ku, 113-0033 Tokyo, Japan}
\begin{abstract}
Homeostasis is essential to the proper functioning of biological systems. Stability of gene expression, excitation/inhibition balance in neuronal networks, and hormonal regulation of blood sugar  are all examples of homeostatic feedback operating at the molecular, circuit, or organismal scale. ``Biophysical controllers'' that have evolved to carry out this function operate under severe constraints: their observations, internal processing, and the resulting actions may be noisy and delayed; their actuators may be saturating and non-negative; their internal representations and memory may be limited. This creates a significant knowledge gap between the biophysical reality on the one hand, and the workhorse models of control theory -- e.g., linear-quadratic-gaussian (LQG) or proportional-integral-derivative (PID) paradigms -- on the other. To close this gap, we study the general problem of homeostatic control under biophysical constraints, applicable across biological systems and scales. We start with a toy model setup for which we compute the analytical LQG reference, and systematically add complex controller features and constraints. Throughout, we use a combination of theory, JAX-based numerical optimization, and matched benchmarks to maintain focus on realism and understanding rather than black-box performance. We finish with realistic and interpretable push-pull architectures that non-linearly combine multiple elementary memories of past deviation, properly discount controller's own actions, and maintain robustness to internal noise and parameter variation. 
\end{abstract}
\maketitle

\section{Introduction}
A homeostatic system must, in effect, decide which deviations in the controlled variable call for correction, how strongly to respond, and how much of the recent past remains informative. These questions arise in blood-glucose regulation~\cite{Cobelli2009}, calcium regulation~\cite{ElSamad2002}, homeostatic control of neural activity~\cite{Turrigiano1998}, sensorimotor behavior~\cite{Todorov2002}, gene regulation~\cite{Lestas2010}, tissue growth~\cite{Lander2009}, and ecological populations~\cite{Cushing1976}. Their implementations differ, but regulation in each case confronts a physical compromise. Averaging can suppress measurement noise while concealing rapid changes. Strong action can correct a deviation while consuming activity or introducing fluctuations of its own. Delay can make a correction arrive after the state it targeted has changed. The value of memory, the response to evidence, and the expenditure on correction must therefore be understood together.

Existing theories clarify different parts of this problem. Optimal feedback control relates task demands to corrective behavior~\cite{Todorov2002,Nakahira2021,Li2023}, and proportional--integral--derivative (PID) control describes responses to a deviation, its accumulated history, and its rate of change. Delayed PID descriptions account for aspects of postural and flight control~\cite{Peterka2002,Whitehead2022}. 
Biomolecular feedback bounds expose limitations imposed by reaction noise~\cite{Lestas2010}; integral-feedback and molecular PID architectures achieve robust mean adaptation~\cite{Briat2016,Aoki2019,Filo2022}. Feedback can also implement noise filtering~\cite{Hinczewski2014,Hinczewski2016}, while temporal sensing balances noise averaging against the need to predict a changing signal~\cite{Becker2015,Malaguti2021,Poulton2023,Tjalma2023}. Recent work also relates the information transmitted in both directions between sensing and actuation to navigation performance~\cite{Das2026} and to the recovery speed of antithetic feedback controllers~\cite{Tkacik2026AIF}. These perspectives motivate a common question: how do the noise sources, delays, and physical limits of a regulatory system shape an efficient homeostatic strategy?

In control engineering, the connection between PID and optimal control helps distinguish a controller's form from its performance. PID approach prescribes form: it postulates components that respond to a deviation, its time integral, and its rate of change, and searches for good control in a design space that is a simple combination of these elementary linear components,  easily realizable as electronic or digital systems. In contrast, linear--quadratic--Gaussian (LQG) control focuses on maximum performance: it finds the optimal use of observation history for a specified linear plant, Gaussian noise, and quadratic objective, namely, to minimize the mean square deviation away from a setpoint at constrained resource~\cite{Astrom2008}. Both paradigms are linear, but their design spaces and constraints differ. The explicit connection is pedagogically worked out in Supplement Sec.~{S1}. 

In this paper we seek to understand a similar relationship. Just as PID provides a practical controller family for engineering, we wish to explore a tractable family of realistic ``biophysical controllers.'' The basic circuit motifs may differ between the biophysical and the PID paradigms in some aspects yet be analogous in others, as we shall see; importantly, the constraints that evolved biophysical controllers operate under are very different from those relevant for engineered systems. Nevertheless, as was the case with PID and LQG, it will be similarly instructive to compare and contrast the performance of biophysical controllers to the matched LQG reference.

Specifically, we study a minimal model in which a variable relaxes toward its setpoint while driven by a temporally correlated Gaussian disturbance. A controller observes this variable through noisy, delayed measurements and acts through opposing push and pull activities, a common biological motif exemplified by phosphorylation--dephosphorylation cycles~\cite{Goldbeter1981} and the counteracting effects of insulin and glucagon on blood glucose~\cite{Rizza1979}.
Methodologically, we proceed in stages that build up biophysical complexity, using each simpler problem to identify what an added constraint or regulatory operation changes. Concretely, Stage 0 establishes the best tracking precision attainable at each quadratic resource under linear--quadratic--Gaussian control. Stage 1 asks how much of that opportunity can be retained by controllers using simple temporal filters. Stage 2 introduces nonnegative, saturating responses: an actuation limit bounds possible action, while optional activity prices determine which corrections are worth making. Stage 3 adds fluctuations within control pathways and asks how their magnitude, location, and temporal structure alter useful regulation. Stage 4 examines separate push-pull branch responses, richer temporal sensitivity, computation of sensory evidence, and feedback from controller's own activity. Stage 5 addresses robustness: can added structure preserve precision under internal fluctuations and parameter variation?

The staged comparison separates functional requirements from freedom of implementation. A controller might act continuously or wait until deviations become large, use graded responses or nearly its full range, and average past measurements or take their temporal derivative. A feature selected in one optimum need not be required for effective regulation; the set of optimal or nearly optimal solutions may be degenerate, with different parameter settings performing almost equally well~\cite{Mlynarski2021}. We treat such observations as biologically important findings rather than as a technical nuisance, and therefore focus on entire ensembles of optimized controllers characterized by their tracking error, mean activity, and quadratic resource.

\section{Problem setup}\label{sec:setup}
\subsection{What is regulated, observed, and paid for?}
\begin{figure*}[tp]
\includegraphics[width=\textwidth]{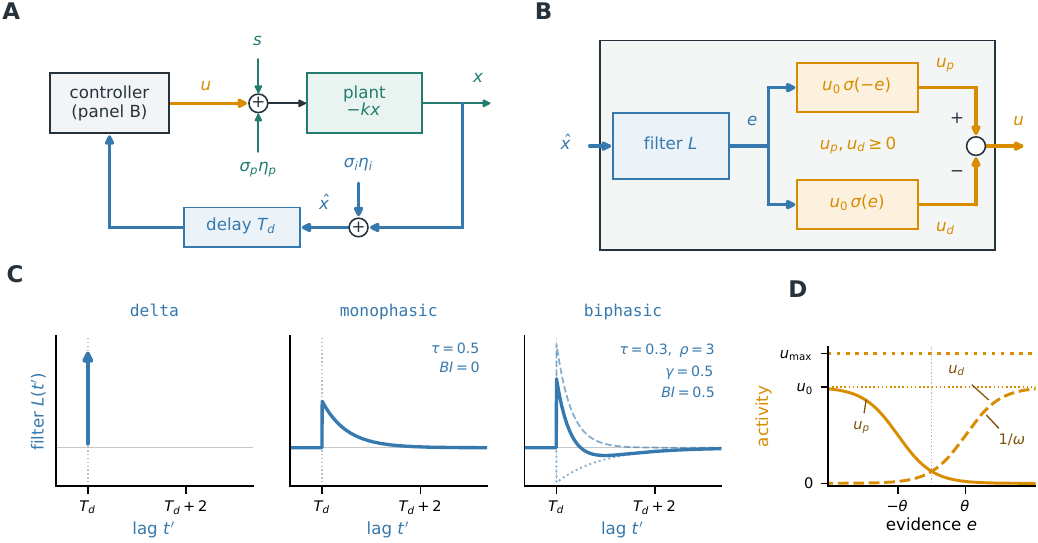}
\caption{\textbf{Biophysical homeostatic regulation typically combines temporal processing with bounded, opposing activities.}
\textbf{(A)} The plant receives a persistent disturbance $s$, independent plant noise $\sigma_p\eta_p$, and net controller action $u$. Sensing noise $\sigma_i\eta_i$ corrupts only the observation $\hat x$, which reaches the controller after delay $T_d$.
\textbf{(B)} Expansion of the controller in A: temporal processing forms evidence $e$; together with the delay shown in A, it implements the filter $L$. Opposite saturating responses produce nonnegative push and pull activities that combine into control action $u$. Blue denotes temporal processing, ochre the response functions, and green the plant.
\textbf{(C)} Filter families of increasing expressivity: the \DeltaC\ reference has no memory after the fixed delay; a \Mono\ filter averages with one exponential; a \Bi\ filter adds an oppositely weighted slow component. Dashed and dotted curves show its two components. \Mono\ and \Bi\ filters have unit $L^2$ norm; \DeltaC\ is an impulse.
\textbf{(D)} Push (solid) and pull (dashed) responses from B. Their maximum is $u_0\leq u_{\max}$; threshold $\theta$ and width $1/\omega$ set activation. Stages 0--1 use signed linear action; Stage 2 adds this bounded push--pull implementation.}
\label{fig:model}
\end{figure*}

We describe a homeostatic variable by its deviation $x$ from a desired setpoint, chosen here as $x_0=0$ for convenience. Positive and negative $x$ denote excursions above and below that setpoint. The physical system being regulated, which we call the \emph{plant}, relaxes naturally at rate $k>0$. Regulation adds a push activity $u_p\geq0$ that increases $x$ (subscript $p$ stands for ``production'') and a pull activity $u_d\geq0$ that decreases it (subscript $d$ stands for degradation). In the simplest additive model, their difference is the net action $u=u_p-u_d$:
\begin{equation}
 \dot x=-kx+s+u_p-u_d+\sigma_p\eta_p.\label{eq:x}
\end{equation}
The disturbance $s$ represents a changing external drive, whereas $\sigma_p\eta_p$ represents rapid fluctuations within the plant (plant noise). Figure~\ref{fig:model}A separates these physical inputs from noise introduced when the controller measures $x$.

A disturbance often persists long enough that its recent history helps predict its future. We represent that persistence by an Ornstein--Uhlenbeck process,
\begin{equation}
 \dot s=-s+\sqrt{2}\,\eta_s.\label{eq:OU}
\end{equation}
Here $\eta_s$ is zero-mean standard Gaussian white noise, the rapidly varying drive of $s$. This noise, and all other white noises introduced later, are assumed independent, with $\mathbb E[\eta_\mu(t)\eta_\nu(t')]=\delta_{\mu\nu}\delta(t-t')$. The stationary disturbance has a Gaussian distribution with variance one and exponentially decaying correlation, $\mathbb E[s(t)s(t+t')]=e^{-|t'|}$. Its variance and correlation time set our units of disturbance and time. Hence, all times (rates) are measured in units of the (inverse) disturbance correlation time. The plant's relaxation time is $1/k$: a plant with $k<1$ relaxes more slowly than the disturbance decorrelates; $k>1$ gives faster natural relaxation. The coefficient $\sigma_p^2$ sets the magnitude of the additional plant noise in Eq.~\eqref{eq:x}.

The controller does not observe $s$ directly. It measures the regulated variable through an independent sensing noise,
\begin{equation}
 \hat x=x+\sigma_i\eta_i,\label{eq:observations}
\end{equation}
and at time $t$ can use only measurements made up to time $t-T_d$. Importantly, while plant noise changes the state of the plant itself, sensing noise corrupts its measurement,\footnote{The white-noise observation is understood through finite-time measurements: averaging over a bin $\Delta t$ gives sensing-noise variance $\sigma_i^2/\Delta t$.} and sensing delay $T_d$ makes the newest available measurement stale. Later, in Stage 3, we add action noise and delay. 

The purpose of regulation is to keep $x$ near its setpoint of zero. We measure the precision of regulation by the stationary mean-square tracking error,
\begin{equation}
 D=\mathbb E[(x-x_0)^2]=\mathbb E[x^2].\label{eq:tracking}
\end{equation}
The expectation is an average over stationary fluctuations, equivalently a long-time average in the ergodic regime. To describe the activity used to achieve that precision, we keep two measures:
\begin{align}
 A&=\mathbb E[u_p+u_d],\nonumber\\
 R&=\mathbb E[u_p^2+u_d^2].\label{eq:resource}
\end{align}
Mean activity $A$ measures the summed activity of both push and pull branches, not the number of corrective events. Quadratic resource $R$ gives greater weight to large instantaneous activities and is a simple model for increasing marginal control costs that have been documented in some systems~\cite{Lewis2014,Cerretelli1976}; as we shall see, a price on $R$ can favor a different response regime from a price on $A$. Our goal  will be to minimize tracking error at different actuation limits and activity prices, as specified later, in Eq.~(\ref{eq:loss}).

Opposing activities illustrate why net correction alone does not measure expenditure. For a given $u=u_p-u_d$,
\begin{equation}
 R=\mathbb E[u^2]+2\mathbb E[u_pu_d].\label{eq:overlap}
\end{equation}
The second term pays for activities whose effects cancel. The \emph{overlap fraction}, $2\mathbb E[u_pu_d]/R$, measures this share of quadratic resource.
Stages 0--1 use signed action (positive or negative) directly and use $R=\mathbb E[u^2]$ with no overlap. Stage 2 models the two nonnegative activities explicitly, and must, therefore, also deal with the potential overlap.
\subsection{Which controller features can change?}
Our biophysical controllers first combine past measurements into a scalar \emph{evidence} $e(t)$ and then convert it into action (Fig.~\ref{fig:model}B). Their memory is described by a causal temporal filter $L$:

\begin{equation}
 e(t)=\hat L\hat x(t)=\int_0^\infty L(t')\hat x(t-t')\dd t',\qquad \|L\|_2=1.
\end{equation}
The lag $t'$ specifies how old a measurement is. Normalizing regular filters separates their temporal shape from the response amplitude and fixes the variance of the directly filtered sensing noise at $\sigma_i^2$. 

We use three filter families, schematized in Fig.~\ref{fig:model}C. The \DeltaC\ reference uses only the newest permitted measurement. A \Mono\ exponential averages measurements over one timescale; a \Bi\ filter can compare recent measurements with older, oppositely weighted ones. Such restricted filters provide tractable descriptions of temporal processing~\cite{Chichilnisky2001,Becker2015}:
\begin{equation}
 L(t')=\frac{(1-\gamma)e^{-(t'-T_d)/\tau}-(\gamma/\rho)e^{-(t'-T_d)/(\rho\tau)}}{Z},\label{eq:kernelfamily}
\end{equation}
for $t'\geq T_d$, where $T_d$ is the sensing delay. Measurements newer than $T_d$ are unavailable, so $L=0$ at shorter lags. The fast memory time is $\tau>0$, the slow time is $\rho\tau$ with $\rho\geq1$, and $\gamma\geq0$ sets their relative weights (Supplement Sec.~{S4}). The signed filter area is proportional to $1-2\gamma$. Thus $\gamma=1/2$ gives balanced positive and negative areas for $\rho>1$, whereas $\gamma>1/2$ gives a negative signed area.
Setting $\gamma=0$ gives the \Mono\ family. We use \Bi\ as the name of the two-mode family of Eq.~(\ref{eq:kernelfamily}), including its non-biphasic limits. Note that scale of the evidence $e$ still depends on filter duration: e.g., a unit-norm \Mono\ filter has response $\sqrt{2\tau}$ to a constant unit input (its DC gain).

We summarize the sign structure of the filter by the balance index (BI),
\begin{equation}
 \shape=\frac{\int_0^\infty[-L(t')]_+\dd t'}{\int_0^\infty|L(t')|\dd t'},\qquad [a]_+=\max(a,0).\label{eq:phenotype}
\end{equation}
BI is zero for a nonnegative filter and $1/2$ for balanced positive and negative areas. Within this family, balanced area and $\shape=1/2$ occur at $\gamma=1/2$. Positive gain and time rescaling leave it unchanged. Lobe widths and separation remain independent properties, so equal BI need not mean equal temporal processing.

Stage 0 defines a theoretical LQG benchmark which is not restricted to our parametrized filter family. Stage 1 uses our filters, whose output translates into a signed linear control action $u=-ge$ with gain $g\geq0$: positive evidence produces a downward correction. Stage 2 keeps the same filters but delivers correction through two nonnegative, saturating push-pull responses,
\begin{align}
 u_p&=u_0\sigma(-e;\omega,\theta),\qquad u_d=u_0\sigma(e;\omega,\theta),\label{eq:controller}\\
 \sigma(e;\omega,\theta)&=\left[1+\exp\!\left(-\omega(e-\theta)\right)\right]^{-1}.\label{eq:sigmoid}
\end{align}
The \emph{actuation dynamic range} $u_0$ sets each branch's maximum; $\theta$ sets its activation threshold and $1/\omega$ its transition width. Because the push and pull responses are mirror images of each other, their difference opposes the evidence (Fig.~\ref{fig:model}D). Physical constraints impose an \emph{actuation limit} $u_{\max}$, with $u_0\leq u_{\max}$, hence $A\leq2u_{\max}$ and $R\leq2u_{\max}^2$. This limit bounds expenditure even without an activity price. To separate nonnegative branches from a fixed actuation limit, we later also allow $u_0$ to vary without an upper bound, with activity prices ($\lambda_1,\lambda_2$) imposing optional additional costs.
\subsection{How are strategies compared fairly?}
The biological setting specifies the plant, noise, and delay; actuation limit and activity costs specify which corrections are available and worth making. A physical condition denotes a choice of these fixed parameters. We collect the fixed parameters into $ \boldsymbol\chi$ and the adjustable parameters into $\boldsymbol\vartheta$:
\begin{align}
 \boldsymbol\chi&=(k,\sigma_p^2,\sigma_i^2,T_d,u_{\max},\lambda_1,\lambda_2),\nonumber\\
 \boldsymbol\vartheta&=(u_0,\tau,\rho,\gamma,\omega,\theta).
\end{align}
Stage 0 starts by setting up an optimal LQG comparison reference. Stage 1 considers a biophysical controller optimized with respect to
$(g,\tau,\rho,\gamma)$, where $g$ is the linear gain; the \Mono\ restriction fixes $\gamma=0$, making $\rho$ irrelevant. Stage 2 replaces linear gain $g$ by the nonlinear response parameters $u_0,\omega,\theta$; Stage 3 adds processing and action noise intensities as two extra fixed parameters; subsequent Stages consider more complex controllers and expand $\boldsymbol\vartheta$. 

To balance precision against expenditure, we minimize the total loss
\begin{equation}
 \Loss(\boldsymbol\vartheta;\boldsymbol\chi)
 =D+\lambda_1 A+\lambda_2 R.\label{eq:loss}
\end{equation}
The nonnegative prices $\lambda_1$ and $\lambda_2$ convert mean activity and quadratic resource into contributions to total loss, expressed in units of tracking error. The optimization is
\begin{equation}
\boldsymbol\vartheta^\star(\boldsymbol\chi)=\underset{\boldsymbol\vartheta\in\mathcal A(\boldsymbol\chi)}{\operatorname{argmin}}\,\Loss(\boldsymbol\vartheta;\boldsymbol\chi),\label{eq:optimization}
\end{equation}
where $\mathcal A$ contains the parameter choices in the selected filter and response families that give stable stationary operation with $u_0\leq u_{\max}$. Stages 0--1 set $\lambda_1=0$. The baseline with  physical limits alone minimizes $D$ at finite $u_{\max}$, with $\lambda_1=\lambda_2=0$; the resulting $D$, $A$, and $R$ describe its precision and activity.

For the linear plant, Gaussian disturbance and observation noise, let $D^*(R)$ be the least tracking error attainable at quadratic resource $R$ by any controller using only the observations available at the time of action. Signed LQG control attains this minimum under the same observations and delay. Varying the quadratic price traces the \emph{LQG front}. For a candidate biophysical controller $j$  using quadratic resource $R_j$, we tune the LQG's price so that it uses the same quadratic resource, $R_j$, and then define
\begin{align}
 b_0(R)&=\frac{D_{\rm open}-D^*(R)}{D_{\rm open}},\nonumber\\
 b_j&=\frac{D_{\rm open}-D_j}{D_{\rm open}-D^*(R_j)}.\label{eq:capture}
\end{align}
Here $D_{\rm open}$ is the error without control. The \emph{control benefit} $b_0$ is thus the fraction of the open-loop error removable by LQG at matched resource $R$ (Supplement Sec.~{S2}). The \emph{realized control benefit} $b_j$ is the fraction of this LQG-available improvement, achieved by a biophysical controller $j$. For example, $b_0=0.1$ means the LQG reference removes $10\%$ of uncontrolled error; $b_j=0.9$ means the candidate biophysical controller captures $90\%$ of that LQG improvement. Their product $b_0(R_j)b_j$ is the fraction of uncontrolled error actually removed by the biophysical controller.
We furthermore call $b_0\geq0.1$ the \emph{controllable regime}, a practical cutoff that keeps negligible opportunities from dominating fractional comparisons. This is an \emph{ad hoc} choice to delineate parameter regions with sufficient tracking opportunity worthy of further exploration in this paper, rather than a formal condition for controllability of a state-space model. 

\section{Results}
\subsection{Stage 0. What tracking improvement is permitted by the available evidence?}\label{sec:lqg}
Our approach is pedagogical: we begin with known analytical LQG results and then use numerical optimization to explore progressively richer biophysical constraints. Before asking how a biological pathway implements correction, we need to know what its observations allow, in principle. The classical LQG solution and its prediction-based extension to delay provide this LQG reference~\cite{KalmanBucy1961,Astrom2008}. Two questions guide the derivation: how much error can action remove, and how much remains because the current state cannot be accurately reconstructed due to noise? State estimation and corrective action answer these questions separately. 
Combining them then gives an optimal LQG temporal filter against which the restricted memory filters (i.e., \DeltaC, \Mono, \Bi) of the biophysical controllers can be compared.
\begin{figure*}[tp]
\centering\includegraphics[width=0.91\textwidth]{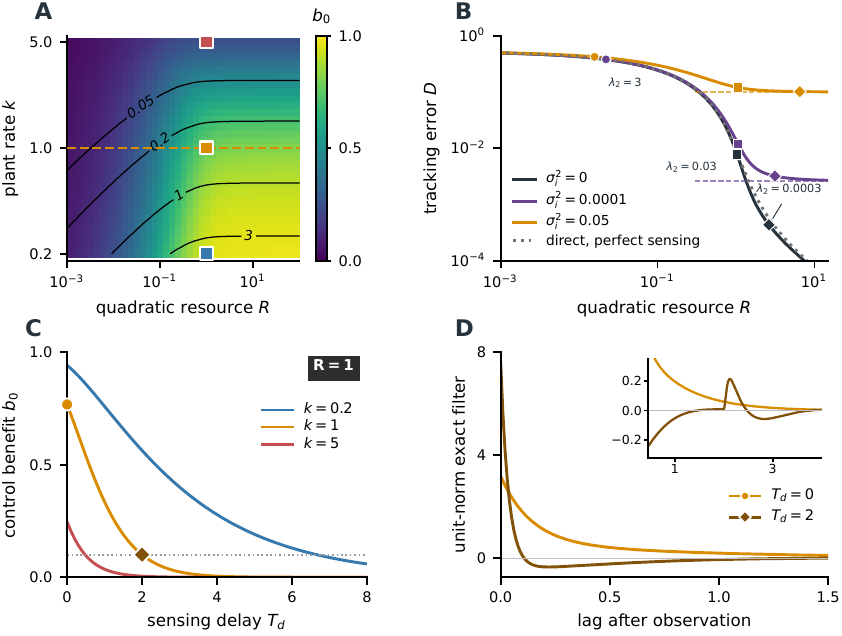}
\caption{\textbf{Stage 0. Available tracking improvement at each quadratic resource under noisy, delayed observation.}
\textbf{(A)} Control benefit $b_0(R)$ (color) and absolute tracking improvement $D_{\rm open}-D^*(R)$ (black contours), versus plant rate and quadratic resource at $\sigma_p^2=\sigma_i^2=0.05$ and zero delay. Colored squares identify $R=1$ and the three plant rates used in C; the ochre dashed line is the $k=1$ slice used in B. Large improvements are available for slow plants if resource is not limiting.
\textbf{(B)} LQG fronts optimally utilizing observation history (solid) at $k=1$, $\sigma_p^2=0.05$, and $T_d=0$. Circles, squares and diamonds mark $\lambda_2=3\times (10^0,10^{-2},10^{-4})$, respectively, on each front. Dark solid: history with perfect sensing. Gray dotted: direct (instantaneous) proportional control $u=-gx$ (Eq.~\eqref{eq:direct}), also with perfect sensing. Finite sensing noise leaves a tracking floor even at large resource (horizontal dashed lines; Supplement Eq.~\textup{(S7)}).
\textbf{(C)} Control benefit versus delay at the three rates marked in A, and fixed $R=1$, $\sigma_p^2=\sigma_i^2=0.05$. Dotted line marks $b_0=0.1$ (controllable regime boundary).
\textbf{(D)} Unit-$L^2$ LQG filters for the conditions marked by the circle and diamond in C. Inset: zoom into filter tails. Lag starts when the delayed observation arrives. The feature near one delay after arrival reflects the intervening-action recurrence in Eq.~\eqref{eq:delayedpredictor}.}
\label{fig:stage0}
\end{figure*}
\subsubsection{How does observed history become corrective action?}
We first take zero sensing delay, $T_d=0$, and a positive quadratic price, $\lambda_2>0$. For $z=(x,s)^\top$, the following matrices encode state dynamics ($A$), actuation ($B$), observation ($C$), noise covariance per unit time ($W$), and the tracking-error weight ($Q$):
\begin{gather}
 A=\begin{pmatrix}-k&1\\0&-1\end{pmatrix},\quad
 B=\begin{pmatrix}1\\0\end{pmatrix},\quad C=(1\ \ 0),\nonumber\\
 W=\begin{pmatrix}\sigma_p^2&0\\0&2\end{pmatrix},\quad
 Q=\begin{pmatrix}1&0\\0&0\end{pmatrix}.
\end{gather}
Allowing signed action with cost $\lambda_2u^2$ supplies a lower bound on the push--pull problem, because overlap adds nonnegative cost. If both $x$ and $s$ are observed exactly, the optimal linear--quadratic control law can be written as $u(t)=-Fz(t)$, where the continuous algebraic Riccati equation determines the feedback gain $F$ via the ``value matrix'' $P$: 
\begin{align}
 A^\top P+PA-PB\lambda_2^{-1}B^\top P+Q&=0,\label{eq:riccati}\\
 F=\lambda_2^{-1}B^\top P&=(F_x,F_s),\nonumber\\
 F_x=\sqrt{k^2+\lambda_2^{-1}}-k,\qquad
 F_s&=\frac{F_x}{k+1+F_x}.\label{eq:fullgain}
\end{align}
$F_x$ opposes the current deviation; $F_s$ counteracts the persistent disturbance before it accumulates into a deviation.

This ideal feedback-plus-feedforward controller observes both the deviation and its cause; our feedback-only controller has only measurements of $x$.
If $x$ is available only through its noisy observation $\hat x$, which has been corrupted by sensing-noise magnitude $\sigma_i^2>0$, the optimal Kalman--Bucy estimate $\bar z$ follows~\cite{KalmanBucy1961,Astrom2008}
\begin{gather}
 \dot{\bar z}=A\bar z+Bu+K_f(\hat x-C\bar z),\label{eq:estimator}\\
 AE+EA^\top-EC^\top\sigma_i^{-2}CE+W=0,\label{eq:filter}\\
 K_f=EC^\top/\sigma_i^2,\qquad u=-F\bar z.\label{eq:noisyfull}
\end{gather}
The optimal solution first estimates the state $\bar z$ and then applies the full-state control law to that estimate (this is known in control theory as ``the separation principle''). The dual algebraic Riccati equation, Eq.~\eqref{eq:filter}, determines the estimation-error covariance $E$ and the Kalman gain $K_f$. The action gain $F$ depends on plant dynamics and the quadratic price; sensing noise changes only the estimate to which $F$ is applied.

In short, full-state control of Eq.~\eqref{eq:fullgain} uses the instantaneous $z$, whereas noisy feedback of Eq.~\eqref{eq:noisyfull} must reconstruct $\bar z$ from the observation history. The resulting total loss separates into tracking error and the cost $\lambda_2R$:
\begin{align}
 \Loss_{\rm LQG}&=\underbrace{\widehat\Sigma_{xx}+E_{xx}}_{D_{\rm LQG}}
 +\underbrace{\lambda_2F\widehat\Sigma F^\top}_{\lambda_2R_{\rm LQG}}\nonumber\\[1ex]
 &=\operatorname{tr}(PW)+\lambda_2FEF^\top.\label{eq:lqgloss}
\end{align}
Here $\widehat\Sigma$ is the stationary covariance of the estimated state $\bar z$. Tracking error includes fluctuations of that estimate and the remaining estimation error. The second line provides a complementary decomposition: the full-state optimum $\operatorname{tr}(PW)$ plus the additional loss $\lambda_2FEF^\top$ caused by uncertainty in the state estimate.

To express this controller directly in terms of observed history, substitute $u=-F\bar z$ into Eq.~\eqref{eq:estimator} and define $M=A-BF-K_fC$. After transients,
\begin{align}
 \bar z(t)&=\int_0^\infty e^{Mt'}K_f\hat x(t-t')\dd t',\nonumber\\
 u(t)&=-\int_0^\infty H(t')\hat x(t-t')\dd t',\label{eq:kerneloptimal}\\
 H(t')&=Fe^{Mt'}K_f\quad(t'\geq0).\nonumber
\end{align}
Equivalently, $H(p)=F(pI-M)^{-1}K_f$, where $p$ is the Laplace variable.
The matrix $M$ generally has two distinct eigenvalues, giving two temporal modes in the observation-to-action filter; complex eigenvalues produce damped oscillatory modes. 
Through $M$, both the quadratic price and sensing noise shape this filter, even though $F$ itself does not depend on $\sigma_i^2$.
\subsubsection{What becomes unknowable during a sensing delay?}
At time $t$, a controller with sensing delay $T_d$ has observations only through $t-T_d$. It first estimates the earlier state and then propagates that estimate through the known dynamics and intervening actions~\cite{Kleinman1969}:
\begin{align}
 \bar z_d(t)={}&e^{AT_d}\bar z(t-T_d)
 +\int_{t-T_d}^{t}e^{A(t-r)}Bu(r)\dd r,\nonumber\\
 u(t)={}&-F\bar z_d(t).
 \label{eq:delayedpredictor}
\end{align}
The corresponding prediction-error covariance is
\begin{equation}
 E_d=e^{AT_d}Ee^{A^\top T_d}
 +\int_0^{T_d}e^{At}We^{A^\top t}\dd t.
 \label{eq:delaycov}
\end{equation}
The exact optimal loss is given by Eq.~\eqref{eq:lqgloss}, with $E_d$ replacing $E$ and $\widehat\Sigma$ now the covariance of the current predicted estimate $\bar z_d$.
Thus delay changes the estimate available to the same optimal action gain $F$; it does not require a new control Riccati equation. If $\Sigma_\infty$ is the uncontrolled covariance, the reduction of total loss has the exact form
\begin{equation}
 \Loss_{\rm open}-\Loss_{\rm LQG}(T_d)=\lambda_2F e^{AT_d}(\Sigma_\infty-E)e^{A^\top T_d}F^\top,
 \label{eq:delaybenefit}
\end{equation}
which decreases monotonically as evidence becomes older. A controller with a longer delay lacks the most recent observations available to one with a shorter delay, so its optimal loss cannot be lower. For $k\ne1$, its generic large-delay factor is $\exp[-2\min(k,1)T_d]$: the slower plant or disturbance mode retains a predictable component longest. At $k=1$, the repeated relaxation rate adds a polynomial prefactor, generically $T_d^2$.
In the cheap-control limit ($\lambda_2\to0$), the loss approaches $(E_d)_{xx}$. Stronger action cannot undo uncertainty accumulated since the last observation.

Equations~\eqref{eq:delayedpredictor} and \eqref{eq:delaycov} define the complete map from delayed observations to action. Its temporal filter combines estimation, prediction, and correction and provides the optimal reference comparison for Stage 1. The intervening-action integral expresses the controller's knowledge of its own effects on the plant. Expressing action through observations alone eliminates this recurrence and can generate features near one delay after arrival in the observation-to-action filter (Supplement Sec.~{S5}).

The first line of Eq.~\eqref{eq:lqgloss} identifies $D_{\rm LQG}$ and $R_{\rm LQG}$ separately. Varying the quadratic price $\lambda_2$ traces out the LQG front $D^*(R)$. Increasing resource improves tracking until uncertainty about the current state becomes limiting. A more detailed comparison successively restricts the measurements available: full knowledge of $(x,s)$, perfect $x$ history, noisy $x$ history, and delayed noisy $x$ history. At the same $R$, each restriction can only increase the least tracking error. These ordered differences separate error increases from hidden disturbance, sensing noise, and delay; they depend on the comparison order (Supplement Fig.~{S1} and Sec.~{S3}).
\subsubsection{Why can memory help even with perfect sensing?}
Perfect sensing with zero sensing delay, $\sigma_i^2=T_d=0$, separates the need to smooth noisy observations from the need to infer the disturbance. Even when $x$ is observed exactly, the part of its velocity not explained by relaxation and action, $\dot x+kx-u=s+\sigma_p\eta_p$, mixes disturbance ($s)$ with plant noise ($\eta_p$) on the right-hand side. For plant noise $\sigma_p^2>0$, filtering this residual gives the estimation error that sets the tail in Eq.~\eqref{eq:zerokernel}:
\begin{equation}
 E=\operatorname{diag}\!\left(0,\sqrt{\sigma_p^4+2\sigma_p^2}-\sigma_p^2\right).\label{eq:zeroerror}
\end{equation}
Writing $h=E_{ss}/\sigma_p^2$ and $a=1+h(1-F_s)$, the estimator satisfies $\dot{\bar s}=-a\bar s+h\dot x+h(k+F_x)x$. Eliminating $\bar s$ yields
\begin{align}
 H_0(p)&=F_x+F_sh\nonumber\\
 &\quad+\frac{F_sh(k+F_x-a)}{p+a},\nonumber\\[1ex]
 H_0(t')&=\underbrace{(F_x+F_sh)\delta(t')}_{\text{impulse}}\nonumber\\[1ex]
 &\quad+\underbrace{F_sh(k+F_x-a)e^{-at'}\Theta(t')}_{\text{tail}}.\label{eq:zerokernel}
\end{align}
Here $\Theta$ is the causal step function. The impulse supplies immediate correction; the tail, whose sign is that of $k+F_x-a$, retains an estimate of the disturbance. This shows that a regular single exponential filter cannot be the generic optimal filter. A narrow, smooth ({\tt delta}-like) response can approximate the immediate correction, but the tail serves a different role: it retains evidence about an unobserved cause of the deviation. 

When plant noise vanishes, the disturbance can be reconstructed from the observed motion and known action: $s=\dot x+kx-u$. In this limit, $h\to\infty$ and $H_0(p)\to F_x+F_s(p+k+F_x)/(1-F_s)$. Its constant term supplies proportional action, while the term in the Laplace variable $p$ supplies derivative action. Averaging sensing noise and inferring disturbance are therefore two distinct reasons for memory.
\subsubsection{When is the opportunity for regulation substantial?}
The uncontrolled stationary tracking error, equal to its loss because no activity is used, is
\begin{equation}
 D_{\rm open}=\Loss_{\rm open}=\frac{1}{k(k+1)}+\frac{\sigma_p^2}{2k}.\label{eq:open}
\end{equation}
It bounds the absolute improvement available at fixed disturbance and plant-noise statistics. Figure~\ref{fig:stage0}A shows where a large control benefit also represents substantial absolute tracking improvement; the highlighted colored markers identify the three plant rates followed through increasing delay in subsequent panels. A fast plant has little error to remove, but can still permit a large fractional improvement. Equation~\eqref{eq:fullgain} gives
\begin{equation}
 \frac{F_x}{k}=\sqrt{1+\frac{1}{\lambda_2k^2}}-1.\label{eq:costspeed}
\end{equation}
The ratio $F_x/k$ compares corrective feedback with the plant's own relaxation. When $\lambda_2k^2\gg1$, feedback is weak relative to natural decay. When $\lambda_2k^2\ll1$, inexpensive action permits feedback to dominate even in a fast plant. The price $\lambda_2$ selects a point on the LQG front; sensing quality and delay determine how accurately the controller can estimate the current state.

With perfect sensing and zero delay, the instantaneous (direct) proportional controller $u=-gx$ is feasible and has
\begin{align}
 D(g)&=\frac{1}{(k+g)(k+g+1)}+\frac{\sigma_p^2}{2(k+g)},\nonumber\\
 \Loss(g)&=\underbrace{D(g)}_{\text{tracking error}}+
 \underbrace{\lambda_2 g^2D(g)}_{\lambda_2R(g)}.\label{eq:direct}
\end{align}
Choosing $g$ of order $\lambda_2^{-1/2}$ makes both loss and tracking error vanish as $\lambda_2\to0$. Figure~\ref{fig:stage0}B expresses this improvement in terms of realized resource, $R=g^2D$: increasing resource removes tracking error with perfect sensing, whereas finite sensing noise leaves an estimation-error floor. Delay reduces the control benefit most rapidly in fast plants (Fig.~\ref{fig:stage0}C), while prediction changes the temporal filter and its signed tail: the circle and diamond on the $k=1$ delay curve give the two filters in Fig.~\ref{fig:stage0}D.
\finding{Finding~1. Strong actuation cannot remove the uncertainty left by noisy or delayed observations.}
{Perfect sensing without delay permits tracking error to vanish as corrective activity grows; sensing noise and fluctuations accumulated during a delay instead leave a floor that further control activity cannot remove. Natural relaxation sets the fluctuation burden on which control acts, so a fast plant can show a large fractional improvement while offering little absolute error to remove.}
\subsection{Stage 1. When does simple temporal memory suffice?}\label{sec:stage1}
The LQG reference combines state estimation, prediction, and the history of its own actions. How much of its performance requires that full temporal structure? Stage 1 retains the signed action, observations, and delay of Stage 0, but restricts the filter in $u=-g\hat L\hat x$ to the families in Fig.~\ref{fig:model}C. A \DeltaC\ filter passes white sensing noise without smoothing, so any nonzero gain requires infinite quadratic resource; comparisons with sensing noise therefore use the \Mono\ and \Bi\ families.
\begin{figure*}[tp]
\includegraphics[width=\textwidth]{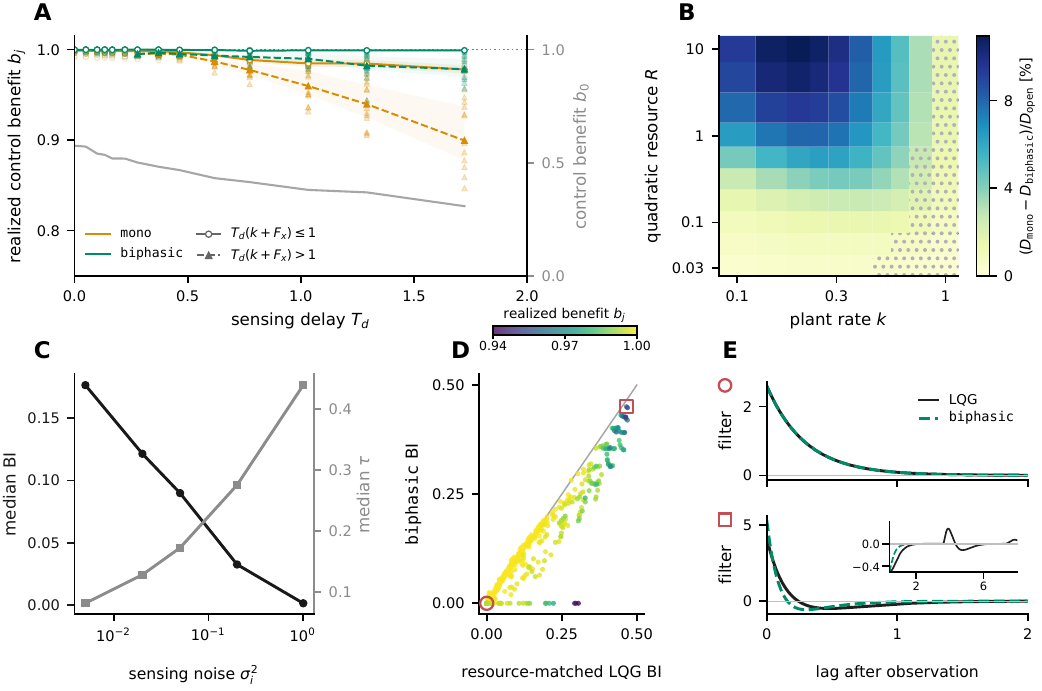}
\caption{\textbf{Stage 1. Simple temporal memory captures nearly all available tracking improvement in most sampled controllable conditions.}
\textbf{(A)} Realized control benefit $b_j$, the fraction of LQG improvement captured at each controller's realized quadratic resource: individual conditions (light points), medians (lines), and interquartile ranges (shading). Open circles and solid lines: delay short relative to the nominal correction time, $T_d(k+F_x)\leq1$. Filled triangles and dashed lines: longer relative delay. Gray curve (right axis): median $b_0$ at the \Bi\ controllers' realized resources.
The sample is drawn from 45 combinations of $k\in\{0.2,0.5,1,2,5\}$, $\sigma_p^2\in\{0.05,0.5,2\}$ and $\lambda_2\in\{0.1,1,10\}$, with 14 sampled delays visible between zero and two; only conditions with $b_0\geq0.1$ for both families are retained.
\textbf{(B)} Tracking improvement from \Bi\ relative to \Mono\ memory, as a percentage of $D_{\rm open}$. Each family separately minimizes tracking error at the indicated quadratic resource $R$. Shown are medians across five plant-noise magnitudes at $T_d=2.15$. Gray dots mark uncontrollable region with median $b_0(R)<0.1$.
\textbf{(C)} Median \Bi\ BI (black circles) and fast memory time $\tau$ (gray squares) across 106 fixed parameter combinations satisfying $b_0\geq0.1$ for both families at every sensing-noise value.
\textbf{(D)} Optimized \Bi\ versus resource-matched LQG BI for 570 comparisons, spanning $k=0.2$--$2$, $T_d=0$--$3.59$ and $\lambda_2=0.1$--$10$. Color shows realized control benefit $b_j$; red $\circ$ and $\square$ locate the examples in E.
\textbf{(E)} Within each example the filters have similar BI, yet the $\circ$ profiles nearly coincide while the $\square$ profiles differ; the inset magnifies signed tails. Filters have unit $L^2$ norm. The examples use $(k,\sigma_p^2,\lambda_2,T_d)=(0.5,0.05,0.32,0)$ for $\circ$ and $(0.2,2,0.1,3.59)$ for $\square$. A,B,D,E use $\sigma_i^2=0.05$.}
\label{fig:stage1}
\end{figure*}
\subsubsection{How much performance does simple memory retain?}
Across many sampled conditions in the controllable regime, both simple families usually capture almost all the available LQG improvement. The controllers are optimized at specified quadratic prices and compared with LQG at their own realized resources (Fig.~\ref{fig:stage1}A). 
Performance approaches the LQG reference particularly closely when delay is short compared with the nominal correction time, $1/(k+F_x)$, where $k+F_x=\sqrt{k^2+1/\lambda_2}$ is the full-state LQG reference's closed-loop relaxation rate at the quadratic price used to optimize the biophysical controller. This scale incorporates both plant relaxation and the quadratic price: inexpensive action makes prompt correction valuable, and delay obstructs that strategy. 

In Fig.~\ref{fig:stage1}A, open circles and solid lines identify conditions with delay no longer than this correction time; filled triangles and dashed lines identify longer relative delays. This separation explains a significant part, but not all, of the variation in control benefit at a fixed absolute delay.
The difference in realized control benefit $b_j$ between \Bi\ and \Mono\ memory is typically below one percentage point, but can be an order of magnitude larger in some conditions.
The near-LQG tracking performance in Fig.~\ref{fig:stage1}A ($b_j$ close to one) is empirical: even without delay, the exact LQG filter need not have the two real exponential components with opposite signs permitted by Eq.~\eqref{eq:kernelfamily} (Supplement Sec.~{S4}).

Where does a second memory component in the \Bi \; filter make the largest difference? At the representative delay $T_d=2.15$, comparing the two families at a common quadratic resource shows the largest benefit from a second memory component in slowly relaxing plants (Fig.~\ref{fig:stage1}B). This benefit grows as more quadratic resource becomes available, but with diminishing returns. Intermediate delays leave enough predictability to make control useful while making its temporal processing important; at very long delays, little opportunity remains even for the exact LQG reference.

Increasing sensing noise at fixed plant rate, plant noise, delay, and quadratic price favors longer averaging and less filter negative area. As $\sigma_i^2$ increases from $0.005$ to $1$ across the same physical conditions, typical BI falls from about $0.2$ toward zero while the fast memory time $\tau$ grows roughly fivefold (Fig.~\ref{fig:stage1}C). Rapid correction transmits sensing fluctuations; longer averaging reduces that contribution while sacrificing temporal resolution.
\finding{Finding~2. A recent time average often captures nearly all attainable tracking improvement, but a temporal-derivative component can improve delayed regulation.}
{Comparing recent and older averages makes correction sensitive to whether a deviation is growing or receding, rather than only to its smoothed size. This is most useful for a slowly relaxing plant when sensing is reliable enough to resolve change, the delay still leaves useful predictability, and enough corrective activity is available to exploit it.}

\subsubsection{Does good performance specify the filter?}
A well-performing restricted filter of a biophysical controller need not reproduce the filter of the matched LQG reference. Figure~\ref{fig:stage1}D makes this comparison systematically via the BI metric. We observe some selected restricted filters to be monophasic even when the resource-matched LQG filter has a negative lobe; we  highlight two examples. The $\circ$ example in Fig.~\ref{fig:stage1}E has near-identical profiles and realized control benefit close to one. The $\square$ example has BI near $0.45$ for both filters but visibly different tails, while retaining about $96\%$ of the LQG reference tracking error improvement. 
A filter's power spectrum---the squared magnitude of its frequency response---alone does not determine its feedback performance: for example, a pure delay will preserve this spectrum but change phase and could worsen tracking (Supplement Sec.~{S17}).
\finding{Finding~3. Near-optimal precision does not select a unique temporal filter.}
{Comparable tracking can be achieved with visibly different signed tails, and equal BI values can conceal different temporal weightings. This flexibility allows different physical memories to realize nearly the same control function, so a negative lobe need not be essential for good performance merely because it appears in the optimal LQG reference.}

\subsection{Stage 2. What does an actuation limit change?}\label{sec:stage2}
Biological actuators cannot produce an arbitrarily strong correction. Stage 2 retains the temporal filters of Stage 1 and implements their output through nonnegative push--pull activities, each with amplitude $u_0\leq u_{\max}$. We first minimize tracking error under this actuation limit alone. We then introduce additional prices, $\lambda_1$ and $\lambda_2$, for mean activity and quadratic resource, to distinguish what the system can do from what is worth doing.
\subsubsection{An actuation limit bounds expenditure even without activity prices}
At fixed $u_{\max}$, the branch activities satisfy $A\leq2u_{\max}$ and $R\leq2u_{\max}^2$. Expenditure is therefore bounded and the control problem is well defined even when $\lambda_1=\lambda_2=0$.
Without control the error is $D_{\rm open}$; unpredictable disturbance and plant noise, imperfect observations, and delay limit the achievable improvement.

The large-actuation limit, $u_0\rightarrow\infty$, connects this setup to Stage 1. For the symmetric pair of sigmoid actuators, choose $\theta=0$ and $\omega=2g/u_0$. Then
\begin{equation}
 u_p-u_d=-u_0\tanh(ge/u_0)\longrightarrow-ge\qquad(u_0\to\infty).\label{eq:capacity-linear}
\end{equation}
The net response becomes linear over any bounded range of evidence, but its resource use does not approach that of the signed Stage 1 controller. At $\theta=0$, the two nonnegative branches sum to $u_0$, so their quadratic resource satisfies $R\geq u_0^2/2$ even when their difference is small. Pricing gross branch resource therefore penalizes this overlapping realization; it is not equivalent to pricing the squared net action in Stage 1.

\begin{figure*}[tp]
\includegraphics[width=\textwidth]{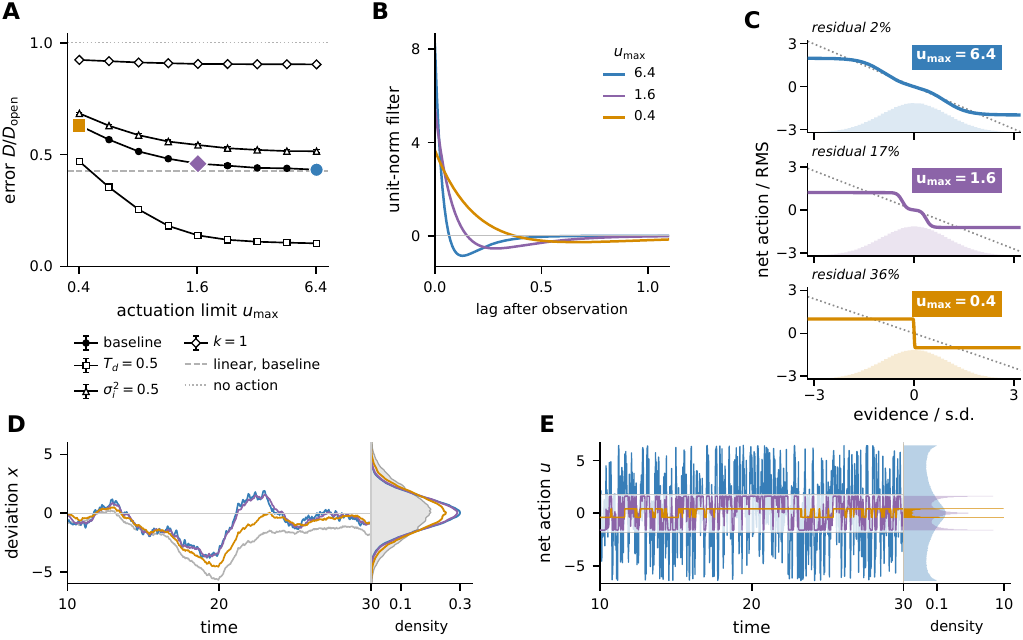}
\caption{\textbf{Stage 2. A tighter actuation limit reduces precision and changes nearly linear correction into saturated action.}
All controllers minimize $D$ with $\lambda_1=\lambda_2=0$. Baseline: $k=0.2$, $\sigma_p^2=\sigma_i^2=0.05$, $T_d=2$.
\textbf{(A)} Error normalized by each condition's uncontrolled error. Legend entries give the sole change from baseline. Light-gray dashed: optimized signed linear two-mode filter without an actuation limit, at baseline; dotted: no action. Colored symbols highlight the three examples in C; error bars are 1 SE over replicate simulations.
\textbf{(B)} Optimized temporal filters of the three highlighted controllers from A, explored further in C--E.
\textbf{(C)} Net action divided by its RMS against evidence divided by its standard deviation, at decreasing actuation limits from top to bottom. Dotted: best affine response approximation; the reported residual is the fraction of net-action variance it leaves unexplained. Shading: stationary evidence distribution.
\textbf{(D)} Deviations under the same external disturbance and plant and sensing noise realizations; gray: no action; stationary marginal densities at right.
\textbf{(E)} Net actions over the same interval. Stationary marginal densities at right on log scale.}
\label{fig:capacity}
\end{figure*}

We minimize $D$ while varying $u_{\max}$, with both activity prices set to zero. Since $\mathbb E[s^2]=1$, an actuation limit of $u_{\max}=1$ allows a net correction as large as the RMS of the disturbance.  At each $R$, the LQG front supplies a lower bound on error under the same plant, observations, noise, and delay: the signed controller can implement the same net action $u_p-u_d$ using no more quadratic resource, since $\mathbb E[(u_p-u_d)^2]\leq R$.
We observe that tightening the actuation limit increases tracking error despite joint re-optimization of the memory and nonlinear response (Fig.~\ref{fig:capacity}A).
At the baseline slow plant and delay, a sixteenfold reduction in $u_{\max}$ raises error by roughly half. As the actuation limit is reduced, the optimal filter memory lengthens (Fig.~\ref{fig:capacity}B).
With ample actuation, the response approaches a linear signed correction, as in Eq.~\eqref{eq:capacity-linear}, and tracking approaches the optimized (and resource-priced) signed linear-filter reference without an actuation limit (dashed line in Fig.~\ref{fig:capacity}A).

Changing physical conditions preserves the qualitative observations of the previous sections (Fig.~\ref{fig:capacity}A): at the same delay and noise, a faster plant gains little relative to its uncontrolled fluctuations because the same delay is longer compared with its relaxation time (diamonds); noisier sensing worsens correction (triangles); and shorter delay allows a much larger benefit (squares). Among the tested perturbations, shortening the delay from $2$ to $0.5$ has the largest effect: with ample actuation, the residual error falls from about $43\%$ of $D_{\rm open}$ at $T_d=2$ to $10\%$ at $T_d=0.5$. Trajectories across plant speeds and sensing-noise levels show how filtered evidence recruits opposing branch activities to regulate the plant (Supplement Fig.~{S8}A--D).

The response curves show how limited actuation changes the way evidence is converted into correction. With an ample actuation limit, only a few percent of the action variance remains unexplained by a linear fit over the realized evidence distribution (Fig.~\ref{fig:capacity}C, upper), consistent with the large-actuation limit in Eq.~\eqref{eq:capacity-linear}. At an intermediate actuation limit, the evidence distribution reaches the curved and saturated portions of the response (Fig.~\ref{fig:capacity}C, middle). At a tight actuation limit, almost any nonzero evidence selects a near-maximal correction (Fig.~\ref{fig:capacity}C, lower). Saturation is thus a property of the response together with the evidence it encounters, rather than merely the existence of a sigmoid actuator nonlinearity.

To illustrate, we compare the controllers on the same realization of the external disturbance and plant and sensing noises. An ample actuation limit permits rapid, strong corrections; a tight limit produces nearly binary, or ``bang-bang,'' action that switches between the two maximal corrections (Fig.~\ref{fig:capacity}D,E). The adjacent distributions show that deviations broaden as the actuation limit decreases, while remaining narrower than without control; the net-action distributions narrow. Exact switching reproduces the tight-limit behavior; at the larger limit, graded responses track slightly better with substantially less resource (Supplement Fig.~{S6}A,B).

Further comparisons jointly optimize the response with each of three filter classes: a single exponential, two exponential modes constrained to keep the filter nonnegative, and two modes allowed to change sign. Only the sign-changing filter substantially improves delayed regulation, reducing error by about $1$--$7\%$ of $D_{\rm open}$ across the reported comparisons at $T_d=2$ relative to the optimized nonnegative filter under the same permitted quadratic resource. Temporal differencing thus remains useful even after the nonlinear responses have been re-optimized under actuation limits (Supplement Figs.~{S5}A,B and {S7}A,B; Sec.~{S10}).

\finding{Finding~4. Tighter actuation limits favor longer averaging and nearly maximal corrections.}
{With ample actuation, the response can remain nearly proportional to evidence; a tight limit instead favors saturated, almost binary action. Longer averaging emphasizes deviations that persist long enough for a weak actuator to correct, even when activity carries no cost.}

\subsubsection{Costs determine when and how strongly to act}
We now add nonzero activity prices to the actuation limit. To understand the effects of costs, consider for the moment the value of a brief action. A net action $u$ changes $x$ by $u\dd t$. Denote the resulting change in optimal future loss by $q\,u\dd t$, so $q$ is the marginal future loss associated with changing $x$: positive $q$ favors pulling down, and negative $q$ favors pushing up.
The restricted filter supplies evidence $e$, which need not equal this optimal marginal value (Supplement Sec.~{S6}).

Activating only the branch that corrects in the required direction, $u_p=[u]_+$ and $u_d=[-u]_+$, implements any signed correction with cost $\lambda_1|u|+\lambda_2u^2$; simultaneous opposing activity only adds expenditure. With full information, the ideal response therefore minimizes $qu+\lambda_1|u|+\lambda_2u^2$ under $|u|\leq u_{\max}$. For $\lambda_2>0$, the optimal policy is
\begin{equation}
 u^*(q)=-\operatorname{sgn}(q)\min\!\left[u_{\max},\frac{(|q|-\lambda_1)_+}{2\lambda_2}\right].\label{eq:softcontrol}
\end{equation}
Linear activity cost creates a quiet zone, $|q|\leq\lambda_1$. Quadratic cost makes correction graded above that threshold, until saturation at $|q|=\lambda_1+2\lambda_2u_{\max}$; the graded interval has width $2\lambda_2u_{\max}$. With $\lambda_2=0$, activity cost instead gives quiet-bang action; with both prices zero, every nonzero $q$ selects maximal correction.
These four laws connect the response types in Fig.~\ref{fig:stage2costs}A and Supplement Fig.~{S3}A to ``minimum-fuel'' and ``smooth hands-off'' control~\cite{Nagahara2016}.

These arguments apply broadly to additive opposing actuators. Their switching variable is the optimal marginal value $q$, rather than raw noisy evidence: they do not require a restricted biophysical controller to switch sharply at every observed fluctuation. A quiet region in its response to $e$ can therefore occur even at zero prices, without contradicting the ideal law in $q$. Plant dynamics, observation quality, and delay determine which parts of the response are visited.

We find that the optimized biophysical responses follow these qualitative distinctions. Without quadratic cost, increasing activity price changes sharp bang-bang into quiet-bang operation (Fig.~\ref{fig:stage2costs}B). Adding quadratic cost smooths the responses and favors graded correction (Fig.~\ref{fig:stage2costs}C). The displayed maps place each controller at its achieved mean activity ($A$) rather than its price ($\lambda_1$). Quiet fraction and transition width distinguish the four response types illustrated in Fig.~\ref{fig:stage2costs}A (Supplement Fig.~{S4}A--C; definitions in Sec.~{S9}). At zero activity price, increasing the actuation limit reduces saturation and improves benefit. Raising the activity price increases quiet time while lowering benefit and resource (Supplement Fig.~{S4}D--H).

\subsubsection{Precision can be retained while activity falls}

\begin{figure*}[tp]
\includegraphics[width=\textwidth]{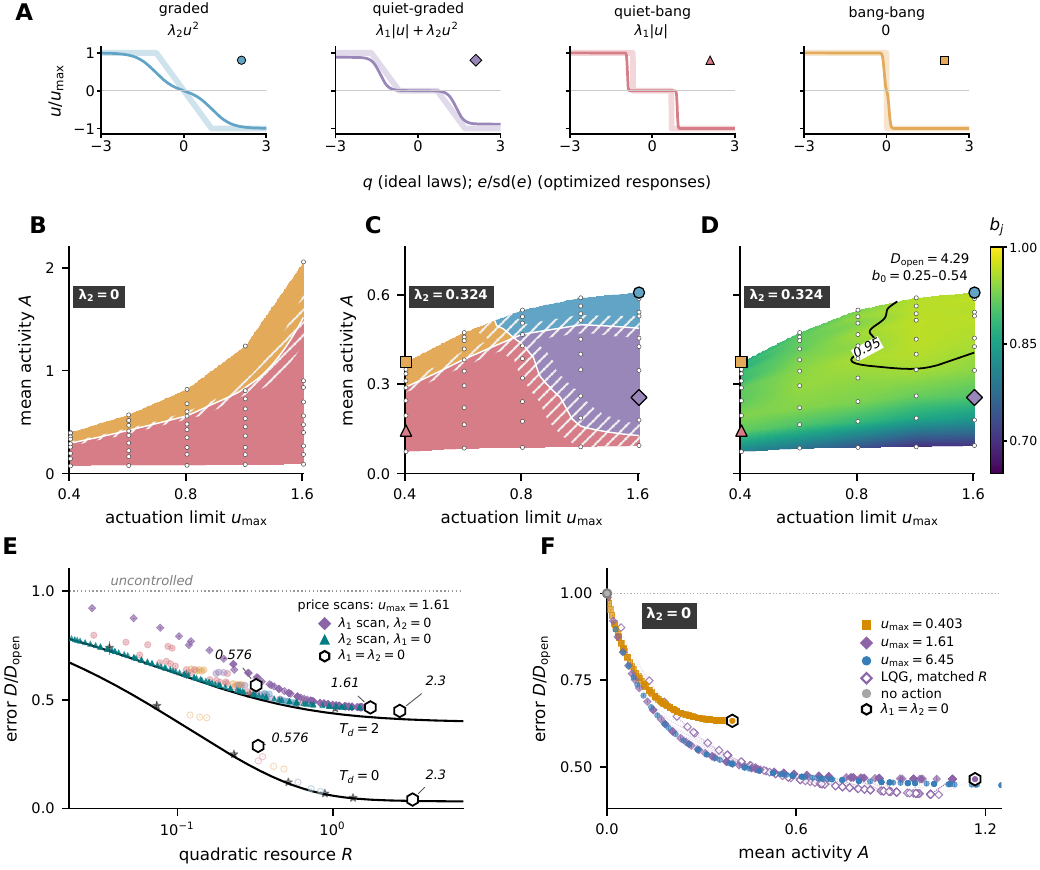}
\caption{\textbf{Stage 2. Activity costs select quiet operation and trade precision for reduced expenditure.}
\textbf{(A)} Pale curves: ideal laws from Eq.~\eqref{eq:softcontrol}, with $u_{\max}=1$ and, where present, prices $\lambda_1=0.7$, $\lambda_2=0.5$. Bold curves: optimized examples marked in C,D. The horizontal coordinate is marginal loss $q$ for ideal laws and standardized evidence for optimized responses; the overlay compares shapes only. Colors identify response types in B,C and circles in E.
\textbf{(B)} Response types at $\lambda_2=0$: all selected responses are sharp (bang-bang or quiet-bang).
\textbf{(C)} Response types at $\lambda_2=0.324$. White lines: type boundaries; hatching: regions whose type changes when classification cutoffs vary by $20\%$; dots: evaluated conditions. Continuous observables are interpolated between these points before classification; blank regions lie outside mapped coverage.
\textbf{(D)} Realized control benefit for C; black: smoothed $b_j=0.95$ contour. The $b_0$ range gives the LQG control benefit at the measured resources.
\textbf{(E)} Error versus quadratic resource. Black curves: LQG fronts at $T_d=0,2$; hollow/filled circles: biophysical controllers at $T_d=0$/2, colored by response type. Stars: freely adjustable $u_0$ without an actuation limit, with quadratic cost only. Purple diamonds/teal triangles vary only $\lambda_1$/$\lambda_2$ at $u_{\max}=1.61$, $T_d=2$; the other price is zero. Black-outlined hexagons in E,F mark both prices zero; numbers beside hexagons give $u_{\max}$.
\textbf{(F)} Error versus mean activity as $\lambda_1$ varies with $\lambda_2=0$, at $u_{\max}=0.403$ (ochre squares), $1.61$ (purple diamonds) and $6.45$ (blue circles). Filled: biophysical controllers. Hollow purple diamonds: LQG at each corresponding controller's $R$, plotted at its own $A$; dotted connectors link biophysical with resource-matched LQG controllers. Gray: no action. 
Error bars in E,F are one standard error. B--F use $k=0.2$, $\sigma_p^2=\sigma_i^2=0.05$; B--D,F use $T_d=2$; E shows $T_d=0,2$. Methods: Supplement Secs.~{S9},{S13}.}
\label{fig:stage2costs}
\end{figure*}

High realized control benefit occurs inside the phase diagram near the meeting of diverse response types, despite restrictions on activity and actuation (Fig.~\ref{fig:stage2costs}D).
In the tracking--resource plane, many response types approach the same LQG front; strongly quiet controllers stand out as the family that includes larger departures from the front (Fig.~\ref{fig:stage2costs}E; Supplement Fig.~{S11}A,B). When amplitude is freely adjustable and only quadratic cost is charged, responses remain nearly linear and retain high control benefit across a hundredfold price change (Supplement Fig.~{S3}B--D).

Two prices can select different compromises even at a fixed actuation limit. At comparable precision near $D/D_{\rm open}=0.55$, charging mean activity rather than quadratic resource yields about $23\%$ less activity but roughly twice the quadratic resource ($u_{\max}=1.61$; diamonds and triangles in Fig.~\ref{fig:stage2costs}E). Even at matched $R$, pricing activity selects quieter operation and can reduce tracking benefit (Supplement Fig.~{S5}C,D), concentrating action into fewer, stronger corrections (Supplement Fig.~{S9}).

With quadratic price set to zero, an activity price can substantially reduce expenditure while preserving most of the benefit of control (Fig.~\ref{fig:stage2costs}F). At $u_{\max}=1.61$, raising $\lambda_1$ from zero to about three saves $80\%$ of mean activity while retaining $78\%$ of the zero-price controller's tracking improvement; error rises by about $12\%$ of uncontrolled error. Both controllers retain biphasic filters, but the priced response suppresses weak corrections through a larger quiet region. Actuation limit and delay jointly change benefit and temporal balance (Supplement Fig.~{S10}A,B). Similar benefit is achieved with sigmoid or clipped-ramp responses, while stronger quadratic cost reduces saturation at fixed actuation limit (Supplement Fig.~{S10}C,D).

Quiet biophysical controllers outperform Gaussian LQG at low mean activity, while LQG performs better at high activity (Fig.~\ref{fig:stage2costs}F). This comparison matches $A$, whereas the LQG error bound matches $R$. Implementing each Gaussian LQG command with a single active branch gives $A_{\rm LQG}=\mathbb E[|u|]=\sqrt{2R/\pi}$. Hollow purple diamonds show LQG at the same $R$ as the corresponding biophysical controller: along every dotted connector, LQG has lower error. Quiet operation can therefore use mean activity more efficiently while remaining above the matched-resource error bound (Supplement Sec.~{S13}).

As a curious side observation, we find that efficient tracking under continuously fluctuating disturbance can coexist with persistent autonomous oscillatory cycles after the disturbance and noise are removed. For some controllers, the setpoint is also stable: small perturbations return to zero, whereas larger initial histories approach a cycle. Removing delay eliminates the cycles in the tested cases (Supplement Fig.~{S12}A--C; Sec.~{S16}). This phenomenology invites comparison with cortical processing, where stimulus onset reduces trial-to-trial variability at matched firing rates, including in visual cortex~\cite{Churchland2010}. Recurrent-network models demonstrate input-induced suppression of intrinsic chaotic activity~\cite{Rajan2010}, although whether a related mechanism operates in delayed biophysical controllers remains open.
\finding{Finding~5. An actuation limit creates saturation, whereas activity prices determine when and how smoothly to act.}
{Charging mean activity favors withholding weak corrections and concentrating effort into stronger bouts; charging quadratic resource discourages those strong corrections and favors a graded response. Which strategy is economical therefore depends on whether the biological system pays for total activity or disproportionately for strong corrections.}

\subsection{Stage 3. How does controller noise disrupt control, and what restores regulation?}\label{sec:stage3}
A controller can fail when its own operation becomes noisy. Processing fluctuations can be mistaken for evidence that correction is needed; action fluctuations can make a correctly chosen command unreliable (Fig.~\ref{fig:stage3}A). We expose the Stage 2 baseline with the largest actuation limit ($u_{\max}=6.45$; blue in Fig.~\ref{fig:capacity}) to these two noise sources, first without changing its parameters and then after re-optimization. Plant and sensing noise remain present, the actuation limit is unchanged, and both activity prices are zero. Reduced activity is therefore not rewarded by an explicit price.

\subsubsection{Fixed sensing and action delays add}
Actions also take time to reach the plant. In our stationary, time-invariant models, fixed sensing and action delays $T_s$ and $T_a$ combine into a total delay $T_d=T_s+T_a$. Shifting the controller's histories preserves this equivalence through nonlinear push--pull responses, stationary processing noise, and activity-dependent action noise generated at delivery. 

The equivalence extends to later controllers that remember their own actions, provided those memories retain the correct timing. For example, subtracting an action's predicted effect from a delayed observation requires the prediction at the time that observation was made (Supplement Sec.~{S24\,A}).
\finding{Finding~6. Fixed sensing and action delays constrain control through their sum.}
{Redistributing a fixed total delay between sensing and actuation leaves stationary tracking error $D$, mean activity $A$, and quadratic resource $R$ unchanged. This equivalence concerns pure latency; additional actuator dynamics or feedback from measured delivery can make the location of a delay consequential.}

\subsubsection{Processing noise can drive excessive correction}
Processing noise is a shared, zero-mean Gaussian Ornstein--Uhlenbeck fluctuation $\xi_c$ added to the filtered evidence, so both branches respond to $\hat e=e+\xi_c$. Its stationary standard deviation is $\sqrt{D_{\rm open}}$ in the examples, and its correlation time equals the fast filter time $\tau$. Re-optimizing the memory filter will therefore also change the processing-noise lifetime at fixed stationary variance.
The branches' commanded rates are then $\hat u_p=u_0\sigma(-\hat e;\omega,\theta)$ and $\hat u_d=u_0\sigma(\hat e;\omega,\theta)$: hats distinguish commands that are now, in contrast to Stage 2, are driven by noisy evidence.

Action noise describes independent fluctuations in delivering each branch's commanded activity, as expected for random release, production, or spiking events~\cite{Gillespie2007}. We introduce the terminology ``commanded activity'' because of action noise: commanded activity is the rate set by the controller, while the actual (delivered) control action fluctuates around it. The entry points for the two new types of noise -- before the nonlinear response for processing noise and after the nonlinear response for action noise -- have different consequences. Processing noise strongly affects commands near the steep part of the response but has little effect deep in saturation. Action noise instead grows with commanded activity and remains large in saturation (Fig.~\ref{fig:stage3}B).

The same disturbance produces very different plant trajectories once processing noise is added (Fig.~\ref{fig:stage3}C). Without re-optimization, activity more than doubles, while tracking becomes worse than leaving the plant uncontrolled (Fig.~\ref{fig:stage3}D,E). Re-optimization shortens the filter's fast memory and makes the response shallower (Fig.~\ref{fig:stage3}F,G). Relative to the unadjusted controller, error falls by about $60\%$ and activity returns close to its level before controller noise was added. Regulation recovers, although it remains less precise than before processing noise was introduced. Under a tight actuation limit, processing noise can also remove the tracking benefit of a second temporal component in \Bi \; filters (Supplement Fig.~{S19}).
\finding{Finding~7. Processing noise can make a steep response overreact to unreliable evidence.}
{Fluctuations introduced before the response are converted into corrective commands even when the plant does not require them. Changing temporal processing and softening the response can restore control by suppressing these unnecessary commands.}
\subsubsection{Action noise makes unnecessary activity disruptive}
With action noise alone, mean activity barely changes before re-optimization, yet tracking error increases substantially (Fig.~\ref{fig:stage3}D,E). To understand why, suppose each action event changes the plant by an amount $q_o$ ($q_o=0.3$ in the examples). A branch commanded at rate $\hat u_j$ produces, on average, $\hat u_j\dd t/q_o$ independent Poisson events in a short interval $\dd t$. Let $C_p(t)$ and $C_d(t)$ denote the total action delivered by the push and pull branches up to time $t$, respectively. Each $C_j$ therefore has mean increment $\hat u_j\dd t$ and variance $q_o\hat u_j\dd t$. Since the two branches act independently, the variance of their net effect is
\begin{equation}
 \frac{\operatorname{Var}[\dd C_p-\dd C_d\mid\hat u_p,\hat u_d]}{\dd t}
 =q_o(\hat u_p+\hat u_d).\label{eq:output-variance}
\end{equation}
The mean commanded activity is $A=\mathbb E[\hat u_p+\hat u_d]$, so averaging the right-hand side gives $q_o A$. Action noise thus injects variance into the plant at a rate proportional to mean activity, even when the mean effects of the two branches cancel. For a fixed linear feedback loop, its contribution to tracking error is proportional to mean activity, with a coefficient set by the strength and duration of the plant's response to a delivered fluctuation; changing the controller changes this implicit activity price (Supplement Sec.~{S24}).

Re-optimization lowers the command amplitude and changes temporal processing. Mean activity falls by about $80\%$, while error falls by about a quarter relative to the same controller exposed to action noise without re-optimization. Delay strengthens this constraint because the controller cannot immediately observe and correct fresh action noise, placing an upper bound on mean activity compatible with improvement over no action (Supplement Sec.~{S23}).

When both noises are added, processing noise drives excess commands and action noise makes those commands physically disruptive. Error exceeds twice the no-action error, and its increase over the baseline without controller noise exceeds the sum of the increases caused by the two sources separately. Joint re-optimization restores useful regulation with much lower activity (Fig.~\ref{fig:stage3}C--G).

The selected controllers show different activity plateaus as actuation limits grow under processing or action noise, with corresponding differences in error and resource (Supplement Figs.~{S17}A--C and {S18}A,B). Other starting strategies also benefit from changing filters and responses (Supplement Fig.~{S17}D--F), and the noise-source distinction persists over factor-of-two changes in processing lifetime (Supplement Fig.~{S18}C,D).

\finding{Finding~8. Unreliable actuation can make less activity improve control even when activity carries no explicit cost.}
{Independent fluctuations of opposing actuators add even when their mean corrections cancel, so extra activity can itself disturb the regulated variable. Action noise thus acts as an implicit activity regularizer: restraint can improve tracking even at zero explicit activity price. Processing noise can compound this problem by eliciting unnecessary commands.}

\subsubsection{Re-optimization matches the noise environment}
\begin{figure*}[tp]
\centering\includegraphics[width=\textwidth]{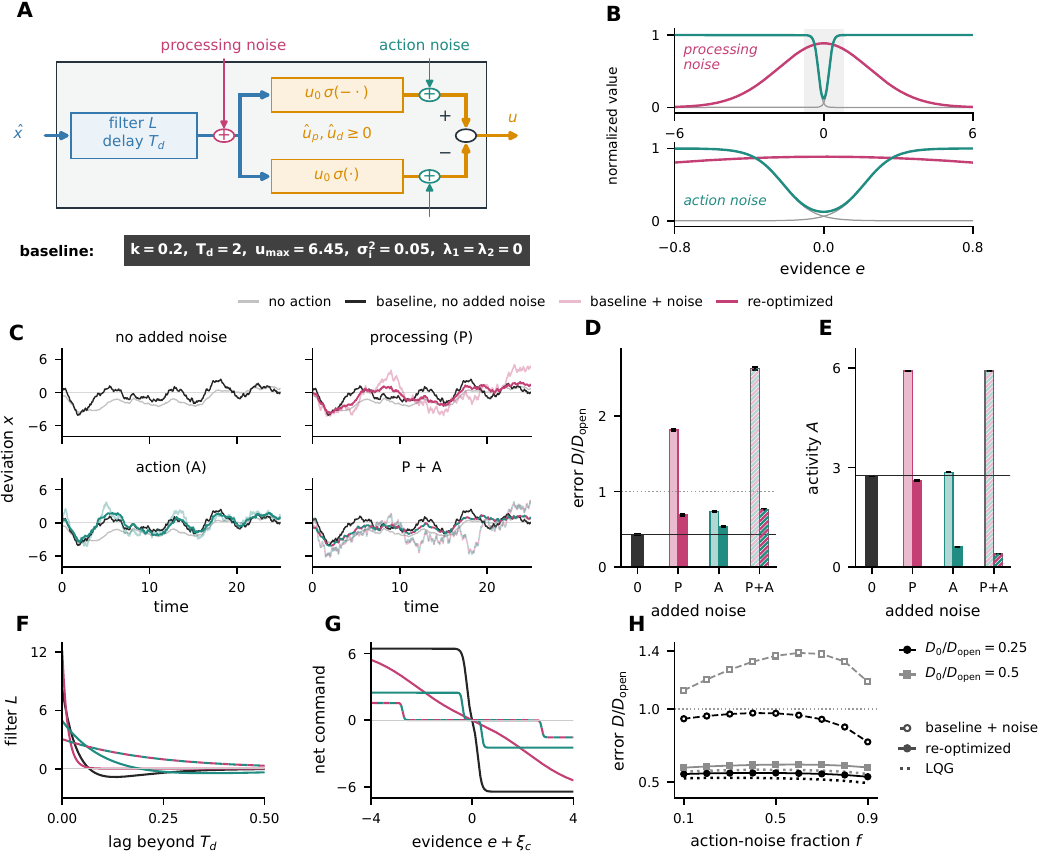}
\caption{\textbf{Stage 3. Controller noise can destroy regulation, but re-optimizing filter and response restores useful control.}
\textbf{(A)} Processing noise (P, magenta) perturbs shared evidence; action noise (A, teal) independently perturbs each branch's action. 
\textbf{(B)} Noise dependence on prescribed evidence. Both views superpose processing-induced net-command variance (magenta), action variance rate (teal), and branch responses (thin gray), in arbitrary units. The lower view zooms into the gray box above.
\textbf{(C)} Plant trajectories under common disturbance and noise histories. Gray: no action; black: baseline without controller noise. Pale colors: baseline exposed to noise without re-optimization; saturated colors: re-optimized. P+A combines both noises at comparable effect magnitude.
\textbf{(D)} Tracking error and
\textbf{(E)} mean activity, with the same color code. Black bars/lines: baseline without controller noise; gray dotted in D: no action.
\textbf{(F)} Unit-$L^2$ temporal filters and
\textbf{(G)} net commands versus noisy evidence. Black: baseline; colors: re-optimized.
\textbf{(H)} Error across calibrated noise partitions: $f$ is the fraction of the LQG reference error contribution $D_0$ assigned to action noise; the remainder is split equally between sensing and processing noise. Hollow dashed: baseline exposed to noise without re-optimization; filled solid: re-optimized. Black circles and gray squares: $D_0/D_{\rm open}=0.25$ or 0.5. Dotted: LQG approximation matched to the observation channel, mean action variance and $R$ (Supplement Sec.~{S21}); gray dotted: no action.
B--G use $\sigma_i^2=0.05$, processing SD $\sqrt{D_{\rm open}}$ and action-event effect $q_o=0.3$ when present; H also varies sensing noise. All panels use $\sigma_p^2=0.05$ and a unit-variance, unit-correlation-time disturbance, giving $D_{\rm open}=4.29$. Error bars are $\pm2$ path-level standard errors; sampling and numerical details are in Supplement Sec.~{S18}.}
\label{fig:stage3}
\end{figure*}

We next vary both noise magnitude and where noise enters the controller. To put different sources on a common scale, we use one fixed LQG controller, matched to the quadratic resource of the baseline without controller noise. The predicted tracking-error contribution in this reference, $D_0$, sets the noise magnitude. We assign a fraction $f$ to action noise and split the remainder equally between sensing and processing noise. At both magnitudes, re-optimization restores regulation across all tested partitions (Fig.~\ref{fig:stage3}H), recovering $90$--$94\%$ of the tracking improvement of an unbounded Gaussian reference matched to the noisy observation channel, mean action-noise variance rate, and quadratic resource. Redistributing noise between sensing and processing can strongly affect fixed controllers, but re-optimization reduces these differences.

From the input-dominated to the action-dominated endpoint, mean activity falls by almost half while tracking error changes much less; biphasic filtering provides a further tracking improvement. Yet a change in noise environment can also make a controller underactive: after transfer from noisy evidence to an action-noise-dominated environment, re-optimization improves tracking by $14$--$16\%$ while increasing activity (Supplement Secs.~{S18}, {S19}, {S20}, and {S21}).

\finding{Finding~9. Matching a controller to a new noise environment can improve tracking by increasing activity.}
{A controller can be overactive when noise triggers unwarranted commands, or underactive when altered evidence rarely activates its response. Successful re-optimization therefore requires matching activation and command strength to the noise environment; neither high nor low activity alone identifies an effective controller.}

\subsection{Stage 4. Which extensions make a controller more effective?}\label{sec:stage4}
The Stage 2 baseline uses one \Bi{} filter and tied, mirror-image push-pull branch responses that share $u_0$, $\omega$ and $\theta$. We now ask when a richer biophysical controller improves regulation: by responding differently to positive and negative deviations, increasing temporal memory, computing evidence from several filtered observations, or remembering its own activity. Four environments isolate reasons these operations could be useful. (i) An OU disturbance drives an \emph{asymmetric nonlinear plant} that amplifies positive deviations more strongly than negative ones. (ii) A \emph{prompt-plus-delayed} disturbance enters the linear plant through fast and slow pathways, so prompt influx predicts a delayed load. (iii) A \emph{slow-rise-fast-fall} disturbance drives the linear plant with randomly arriving signed pulses whose buildup is slower than their withdrawal. (iv) A \emph{saturating-reservoir} disturbance enters the linear plant after doses are stored and released at a saturating rate, making large arrivals cause prolonged influx. Complete definitions are in Supplement Sec.~{S27}.

We re-optimize each physical controller family to minimize tracking error at a common actuation limit within each comparison, with both activity prices $\lambda_1,\lambda_2$ equal to zero. Matched LQG and neural-network (multilayer perceptron, MLP) comparison references use the physical controller's quadratic-resource budget;
Supplement Sec.~{S27\,A} reports their actual resource use and sensory inputs.  All biophysical controllers use raw delayed, noisy plant observations, retaining plant and sensing noise as in Stage 2, but omit the processing and action noise of Stage 3. Stage 5 will restore these internal fluctuations and add parameter variation.
\subsubsection{Separately parametrized push--pull branches}
We first allow the two branches to respond differently to the same filtered evidence. The nonlinear plant in environment (i) has a quadratic term that amplifies positive deviations, a cubic term that restores large excursions, and a slower recovery variable that opposes sustained deviations (Fig.~\ref{fig:stage4}A). Its driving disturbance remains an OU process: unequal plant responses to positive and negative fluctuations may therefore call for unequal upward and downward corrections.

Allowing the branches to have different amplitudes, thresholds and slopes lowers tracking error by about $20\%$ (Fig.~\ref{fig:stage4}B), while using about $30\%$ less quadratic resource (Supplement Sec.~{S27\,B}). The branches still share one filter: the useful extra freedom is to respond differently to the same evidence (Fig.~\ref{fig:stage4}C). The resulting biophysical controller also outperforms LQG designed for the plant's linear approximation, with signed action clipped to $\pm u_{\max}$ (c-LQG). Giving the branches separate filters or adding activity feedback brings little further improvement. The tested MLP only achieves an error comparable to the biophysical controller despite its greater flexibility.
\finding{Finding~10. Unequal plant responses to upward and downward deviations can favor unequal corrective actions.}
{A symmetric disturbance need not produce a symmetric control problem when the plant amplifies excursions differently on either side of the setpoint. A shared history of the measured variable can still suffice for effective control: the useful extra freedom is to differentially activate the push and the pull branch.}
\subsubsection{Increased temporal memory}
\begin{figure*}[tp]
\centering\includegraphics[width=0.935\textwidth]{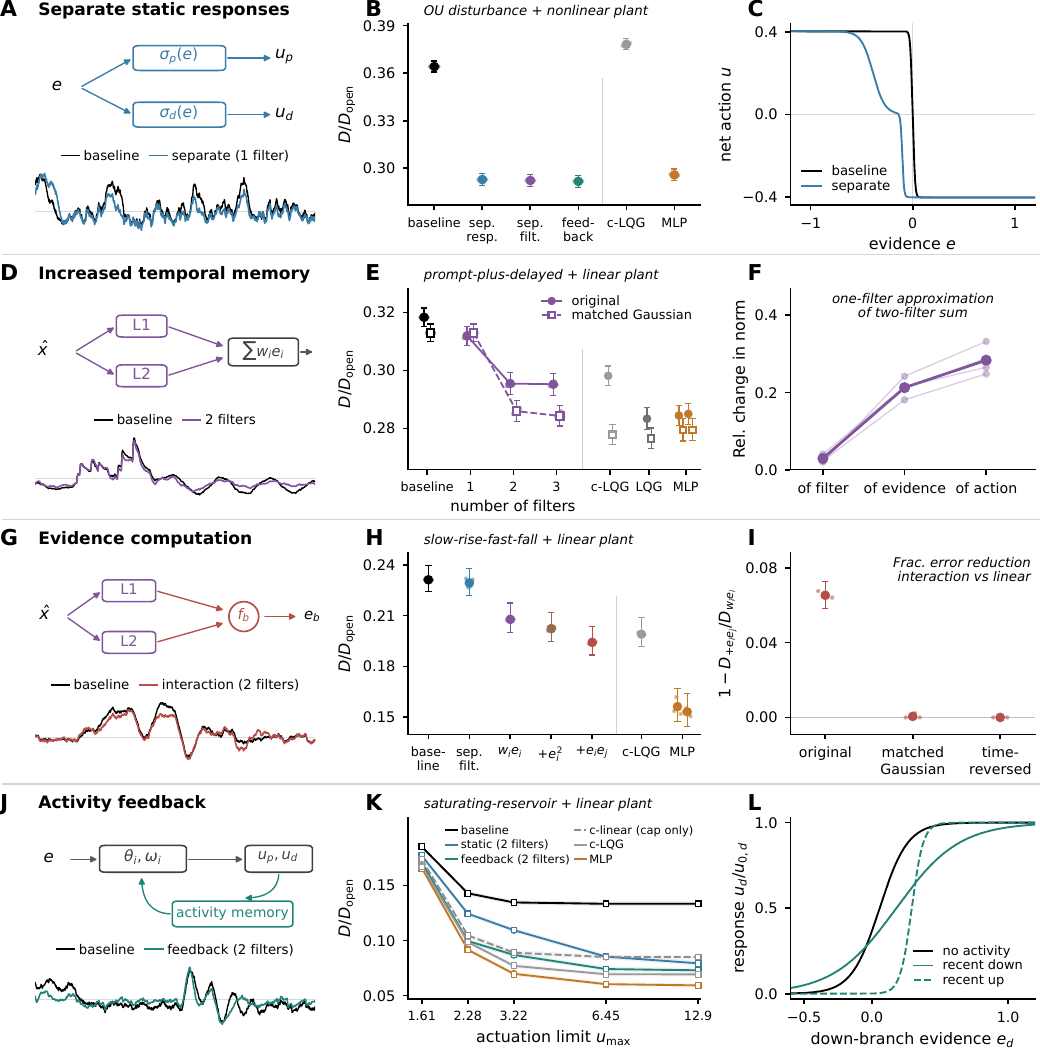}
\caption{\textbf{Stage 4. Additional controller features improve regulation in different environments.}
\textbf{(A)} Separate branch responses on an OU-driven nonlinear plant.
\textbf{(B)} Error for the tied baseline (Stage 2 biophysical controller), separate nonlinear responses for the push and pull branches with the same filter, separate filters for each branch, and including activity feedback.
\textbf{(C)} Net action versus evidence reflects the asymmetry of the nonlinear plant in the optimal biophysical controller (blue).
\textbf{(D)} A biophysical controller with two filters responding to prompt-plus-delayed disturbance.
\textbf{(E)} Error versus filter count for prompt-plus-delayed (filled circles) and spectrally matched Gaussian disturbances (open squares).
\textbf{(F)} Single-filter approximation to the two-filter sum of the optimized biophysical controller. Despite very small change in the filter, evidence and net-action changes are sizable when tested on identical noisy observations. Faint lines show four independent fits (thick line = mean).
\textbf{(G)} Evidence computation based on two filters for a slow-rise-fast-fall stimulus can combine filter outputs linearly, add a term depending on a squared output, or add an interaction involving both outputs.
\textbf{(H)} Allowing the filter outputs to mix linearly decreases tracking error; further gains are possible with nonlinear evidence computation.
\textbf{(I)} Fractional gain from the interaction over linear mixing of evidence becomes negligible for Gaussian and time-reversed disturbances. 
\textbf{(J)} Activity feedback on the saturating-reservoir disturbance.
\textbf{(K)} Error versus actuation limit. Activity feedback (green) provides substantial improvement relative to the baseline or two-filter scenarios. 
\textbf{(L)} Normalized pull response after prescribed branch activity.
Physical controllers minimize $D$ at an equal actuation limit. 
References use the biophysical controller's quadratic-resource budget; c-linear matches only the actuation limit.
Definitions, sampling, and reference details are in Supplement Sec.~{S27}.}
\label{fig:stage4}
\end{figure*}

In environment (ii), the disturbance can be thought of as randomly arriving doses that enter through two parallel pathways. One fast relaxation stage produces prompt influx; a chain of slower stages spreads the remaining influx over a longer delay, as could occur during absorption of a nutrient through parallel transport pathways. The prompt deviation thus signals a load still to come. To exploit the different timescales in this prompt-plus-delayed disturbance, we combine several elementary \Bi{} filters:
\begin{equation}
 e=\sum_{i=1}^{m}w_i e_i,\qquad e_i=\hat L_i\hat x.\label{eq:stage4-bank}
\end{equation}
Each $e_i$ summarizes the same noisy observation with a different temporal weighting; their weighted sum supplies the same scalar evidence to two separately parametrized branch responses. Two filters reduce the post-load undershoots in the illustrated excursion (Fig.~\ref{fig:stage4}D).

Adding a second filter lowers error by about $5\%$ for the prompt-plus-delayed disturbance and $9\%$ for its spectrally matched Gaussian counterpart (Fig.~\ref{fig:stage4}E). The third filter brings little further improvement. The benefit for the Gaussian disturbance control shows that richer temporal correlations alone can make additional memory useful. At the two-filter controller's resource budget, the tested MLP achieves only modest further gains using a much richer set of causal temporal features (Supplement Sec.~{S27\,C}).

The value of this memory depends on how its output drives the nonlinear actuators. 
Separate one-filter least-squares approximations reproduce the effective two-filter shape and the optimal LQG filter closely (cosine overlaps $>0.99$ and $>0.98$, respectively). Yet replacing the two-filter shape by its approximation changes evidence and net action much more appreciably on identical observations (Fig.~\ref{fig:stage4}F). Correlated observations give different temporal components unequal functional weight, so ordinary filter overlap need not predict similarity of the resulting actions.
Exchanging filters and branch responses between controllers confirms that the benefit of added memory depends on matching it to the nonlinear response it drives (Supplement Sec.~{S27\,F}).
\finding{Finding~11. Combining memories on different timescales helps predict disturbances with prompt and delayed effects.}
{A recent deviation can warn of a load still to come, so the value of an observation depends on its age as well as its size. Weighted temporal memories can exploit these contributions, while their matching to the branch responses determines how that evidence becomes useful action. Consequently, even very similar filters can lead to substantial changes in control performance.}
\subsubsection{Evidence computation}
In environment (iii), the disturbance consists of signed pulses that rise slowly and fall rapidly. The same deviation can occur during buildup or withdrawal, when different future loads remain. Multiple filtered observations provide different views of this temporal context. We therefore let each branch compute its evidence from two filter outputs, first by a weighted sum and then with an additional amplitude-dependent or multiplicative, cross-filter term (Fig.~\ref{fig:stage4}G).

Allowing each branch to linearly combine both filter outputs lowers error by about $9\%$ relative to assigning one filter to each branch (Fig.~\ref{fig:stage4}H). Adding a third filter to the weighted-evidence controller brings no appreciable further benefit. Unlike the shared scalar evidence in environment (ii), the two branches can assign different weights to the same two filtered observations. 

Nonlinear evidence computation further improves on this weighted combination. 
The sigmoid argument retains the weighted sum of both filter outputs and adds a term that modulates one output according to either its square or an interaction involving both outputs. Each extension adds one coefficient per branch, hence two parameters; the square and interaction are indicated schematically by $+e_i^2$ and $+e_i e_j$ in Fig.~\ref{fig:stage4}H (Supplement Sec.~{S27\,D}).

The interaction lowers error by a further $6.5\%$ relative to weighted evidence, and by $4\%$ relative to the squared-evidence term with the same parameter count. Its benefit over weighted evidence becomes negligible for a spectrally matched Gaussian disturbance and for time-reversed pulses (Fig.~\ref{fig:stage4}I). Both controls preserve the source autocovariance; each controller family is optimized for the source on which it is tested. The benefit of this interaction therefore depends on the asymmetric, non-Gaussian temporal structure of the disturbance, beyond its power spectrum. The richer MLP achieves still lower error at the interaction controller's resource budget (Fig.~\ref{fig:stage4}H).
\finding{Finding~12. Combining temporal observations can improve the evidence for corrective action.}
{Allowing each branch to combine filtered observations improves precision before nonlinear interactions are added. For asymmetric pulses, an interaction supplies a further benefit that becomes negligible in the Gaussian and time-reversed controls. Useful evidence computation depends on relations between observations, not only the number of memories.}
\subsubsection{Feedback from controller's own activity}
The same measured deviation can reflect a new disturbance or a persistent load that has already required substantial correction. Remembering past actions helps distinguish these situations. Combining motor-command history with sensory feedback also supports state estimation in sensorimotor control~\cite{Wolpert1995}. We test activity-dependent responses in environment (iv), where a reservoir stores randomly arriving doses and releases them at a saturating rate, followed by a fast relaxation stage before they reach the linear plant. Large arrivals therefore cause prolonged influx; past branch activity can help adjust the response during these sustained episodes (Fig.~\ref{fig:stage4}J).

For a linear plant with known actuation, the contribution $c$ of past commands to the plant deviation obeys $\dot c=-kc+u$, where $k$ is the plant relaxation rate and $u=u_p-u_d$ is the net action. Subtracting this predicted contribution, evaluated at the observation time, with coefficient one separates the disturbance-driven deviation from the controller's own effects, as in the LQG construction (Supplement Sec.~{S27\,G}). Our biophysical controllers use action history differently: it changes branch thresholds and slopes, while the sensory input remains the raw observation. Thus activity feedback modifies the response to new evidence rather than subtracting the predicted plant response from that evidence.

Writing $a_j$ for the exponentially averaged activity of branch $j$, we let past activity change both branch responses:
\begin{align}
 \tau_j\dot a_j&=-a_j+u_j,\label{eq:stage4-activity}\\
 \theta_i(t)&=\theta_{i,0}+\sum_j B^\theta_{ij}a_j(t),\label{eq:stage4-threshold}\\
 \omega_i(t)&=\omega_{i,0}\exp\!\left[\sum_j B^\omega_{ij}\frac{a_j(t)}{u_{\rm ref}}\right].\label{eq:stage4-modulation}
\end{align}
Here $i,j\in\{p,d\}$ label the push and pull branches: $i$ is the branch whose response changes and $j$ is the branch supplying the activity history. The constant $u_{\rm ref}$ sets the activity scale. Equation~\eqref{eq:stage4-threshold} moves the activation threshold according to past activity; Eq.~\eqref{eq:stage4-modulation} changes the slope of the response. The memory timescales and coupling strengths are optimized along with the sensory filters and static responses. Related uses of activity history occur in neural spike-history models~\cite{Pillow2005}, short-term synaptic depression~\cite{Tsodyks1997}, and activity-dependent receptor adaptation in bacterial chemotaxis~\cite{Yi2000}.

Activity feedback lowers error relative to separate static responses with the same two-filter sensory architecture throughout the tested range of actuation limits (Fig.~\ref{fig:stage4}K). The reduction reaches about $21\%$; at $u_{\max}=6.45$, error falls by $13\%$ while quadratic resource falls by $64\%$. At the smallest limits feedback uses more resource, so its value is not uniformly a saving in activity or expenditure. MLP and c-LQG references attain lower error at the physical controller's resource budget; the ten-filter clipped linear comparator (c-linear) matches only the actuation limit (Supplement Sec.~{S27\,E}).

The response curves show how action memory affects the branch nonlinearities. At the same instantaneous evidence, recent pull-branch activity makes the pull response shallower, whereas recent push-branch activity shifts it to higher evidence and steepens it (Fig.~\ref{fig:stage4}L). Conditioning the response on recent effort thus lets the controller adjust correction to a persistent hidden load even when its current sensory evidence is unchanged.
\finding{Finding~13. Remembering corrective effort can improve precision without increasing resource use.}
{For a disturbance that continues to feed a hidden load into the plant, the same sensory evidence can call for different responses depending on how much corrective effort has already been applied. Activity-dependent shifts in threshold and gain make use of this memory, allowing the controller to adjust its response to both the measured deviation and its recent actions.}

\subsection{Stage 5. Can extra controller features preserve function as its components fluctuate?}\label{sec:stage5}
Stage 4 asked which controller extensions improve precision in a fixed environment. We now test whether an initially equivalent but architecturally expanded controller can preserve that precision after re-optimization under added processing noise, action noise, and trial-to-trial variation in its parameters and the plant relaxation rate.

\subsubsection{Preserving precision as components fluctuate}
We use the saturating-reservoir (iv) disturbance of Stage 4 for our test. The optimized one-filter, tied-branch baseline is embedded in an expanded biophysical controller that produces exactly the same actions before the added fluctuations are introduced (Fig.~\ref{fig:stage5}A). 

The expansion combines three sensory filters, quadratic evidence computation, activity feedback, and an adjustable subtraction of the predicted plant response to past commands from the sensory input.
This subtraction removes the predicted effect of past commands from the input to the filters; activity feedback instead changes how the branches respond to their evidence. Altogether, the expanded biophysical controller has 60 adjustable parameters compared with six parameters for the baseline; each architecture stays fixed during re-optimization (Supplement Sec.~{S28}).

Processing noise is independent across the expanded controller's filters and branches; the tied baseline shares one processing fluctuation between its branches, and both architectures share sensory noise between branches. Action noise fluctuates independently between branches. Parameter draws, including variation in plant relaxation rate $k$, remain fixed within each trial, mimicking inter-organismal variability or extrinsic noise. We increase internal-noise amplitude scale $a$ and parameter standard deviation $\sigma$ together along a dimensionless coordinate $\phi$, with $a=\phi/2$ and $\sigma=\phi/5$. These factors approximately calibrate the scale of fluctuations so that both fluctuation sources cause appreciable effects and neither dominates. At $\phi=0$, the added fluctuations vanish, while disturbance, plant noise and sensory noise remain; we refer to this as   \emph{the nominal condition}.

Our goal is to preserve is the simple controller's nominal precision: $D/D_{\rm base}\leq1.05$, where $D_{\rm base}$ is its error at $\phi=0$, together with a common quadratic-resource ceiling $R\leq3.5$. Thus the added fluctuations must leave error no more than $5\%$ above the simple controller's nominal error, without exceeding the resource ceiling. To that end, 
we re-optimize each controller while exposed to different fluctuation strengths up to $\phi_{\max}$, then test the fixed optimized design with new noise realizations and trial-specific parameter draws. Each point in Fig.~\ref{fig:stage5}D reports error at the corresponding endpoint; the curves compare separately optimized controllers.

Without re-optimization, error increases by roughly one to two orders of magnitude over the tested endpoints $\phi_{\max}=0.1$--$1$. Re-optimizing the simple controller helps but not sufficiently to meet the 5\% precision requirement at $\phi_{\max}=0.1$. The expanded controller, in contrast, preserves its tracking performance through $\phi_{\max}=0.5$, where the re-optimized simple controller has about one-third more error (Fig.~\ref{fig:stage5}D). At $\phi_{\max}=1$, the expanded controllers' errors are about $5$--$8\%$ above $D_{\rm base}$, and the precision requirement is no longer strictly cleared. Successful expanded controllers also retain or improve baseline precision at zero added fluctuations within the resource budget (Supplement Fig.~{S20}A,B). Robustness is therefore gained without sacrificing the original function in the nominal environment.
\finding{Finding~14. With re-optimization, extra controller features can preserve existing precision as when its components or the plant become less reliable.}
{Optimization can use the additional flexibility to compensate for internal noise and variation within a common resource budget, over a range where re-optimizing the simpler controller falls short. Additional controller features can therefore maintain an established function across changing conditions, as well as improve precision in a fixed environment.}
\subsubsection{Preserving function with initially sensitive combinations fixed}
Does high robustness require changes to the parameter combinations that initially matter most? We identify these combinations by asking how small parameter displacements change the regulated trajectory under the same disturbance and noise. The response matrix $G_x=2\langle\nabla_q x\,\nabla_q x^{\mathsf T}\rangle$ averages over time and paths at the nominal condition; the coordinates $q$ express parameter changes in units of their prescribed trial-to-trial variation. We use the 58 smooth coordinates, excluding the two actuator amplitudes because their response can be nonsmooth at the actuation limit. The eigenvectors of $G_x$ identify parameter combinations, and their eigenvalues measure how strongly those combinations affect the trajectory. A few dominate, while the rest span many orders of magnitude in sensitivity (Fig.~\ref{fig:stage5}B).

This broad spectrum connects to sloppy-model geometry~\cite{Gutenkunst2007,Iyer2023} and soft modes in optimization~\cite{Bauer2025}. Here sensitivity measures departure from a reference trajectory, not deterioration of tracking precision: two different trajectories can have the same mean squared deviation. Mathematically, $G_x$ is the local Hessian of squared trajectory mismatch; it is only one contribution to the Hessian of tracking error (Supplement Sec.~{S29}).

We use three independently prepared nominal controllers and three paired counterparts prepared under weak added fluctuations, giving six starting controllers for the same robustness comparison. The leading three combinations account for more than $99\%$ of initial trajectory sensitivity. Holding them fixed tests whether the remaining flexibility can preserve precision while these initially dominant combinations stay unchanged. Re-optimizing the other smooth combinations and both actuator amplitudes succeeds through $\phi_{\max}=0.5$ from all six starts (Fig.~\ref{fig:stage5}D). Prior exposure to weak fluctuations is therefore unnecessary for successful robustness re-optimization for much larger fluctuations. 

Other initial preparations and restrictions also preserve function, although success is not universal (Supplement Fig.~{S20}C; Supplement Sec.~{S29\,B} and Table~{S12}). The small precision gap between restricted and unrestricted controllers narrows at the end of optimization (Supplement Fig.~{S20}D).

Fixing parameter combinations does not fix their functional effects. After restricted optimization through $\phi_{\max}=0.5$, total sensitivity $\operatorname{tr}G_x$ falls by more than thirtyfold. The original three directions now capture only about half of the final sensitivity, while the final controller's own leading three directions still capture more than $90\%$ (Fig.~\ref{fig:stage5}B,C). Their decreasing overlap shows that the dominant directions have rotated during re-optimization. Robustness thus accompanies both weaker trajectory responses and a change in which parameter combinations matter most.
\finding{Finding~15. Robustness can improve while initially sensitive parameter combinations stay fixed, but their functional role can change.}
{Adjusting the remaining parameters and actuator amplitudes can weaken the effects of perturbations along the fixed directions. Over wider fluctuation ranges, sensitivity remains concentrated in a few combinations, yet those combinations readjust: a flexible redistribution of sensitivity, rather than an unchanged functional core, accompanies preserved regulation.}
\subsubsection{Different trajectories can preserve the same function}
\begin{figure*}[tp]
\centering\includegraphics[width=\textwidth]{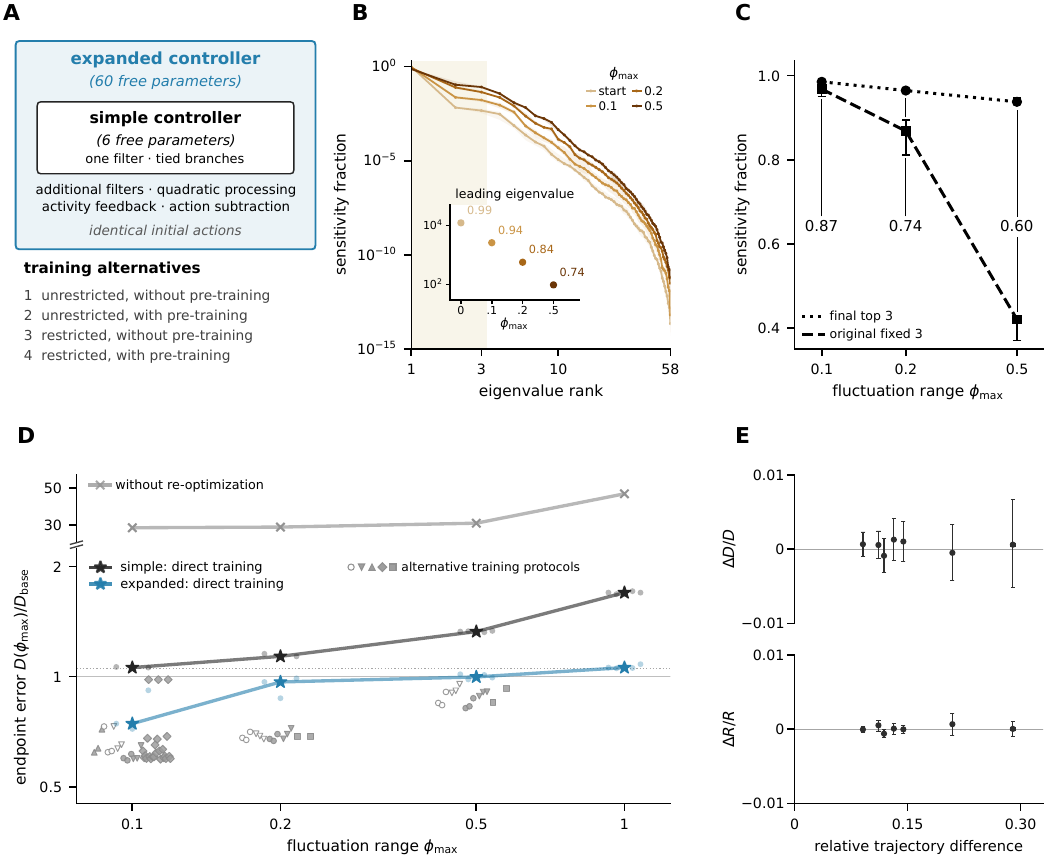}
\caption{\textbf{Stage 5. Added controller features can help preserve precision under fluctuations while retaining trajectory variability.}
\textbf{(A)} Simple and expanded controllers with identical initial actions at nominal conditions.
\textbf{(B)} Eigenvalues of nominal trajectory sensitivity, divided by their sum, before and after restricted re-optimization for robustness. Inset: leading eigenvalue and its fraction of total sensitivity.
\textbf{(C)} Fractions captured by the final leading three directions (dotted) and the original fixed directions (dashed). Numbers give overlap of the original and final three-dimensional subspaces (one: identical; zero: orthogonal).
\textbf{(D)} Endpoint error relative to the simple controller's nominal error. Stars: medians of direct training; faint dots: individual fits (three per family at $0.1,0.2$; five at $0.5,1$). Crosses: unchanged controller that hasn't been re-optimized. Small gray symbols: alternative training protocols; diamonds retain only starts meeting the nominal error requirement before continuation (Supplement Table~{S12}). Horizontal lines mark baseline error and the allowed $5\%$ precision tolerance; success also requires $R\leq3.5$.
\textbf{(E)} Fractional changes in nominal $D$ and $R$ versus relative trajectory difference for seven variants of two robust controllers. Difference is normalized by each reference's root mean squared tracking deviation; bars show $95\%$ paired-path intervals.
B,C show medians and interquartile ranges across six controllers, using 16 paths at $\phi=0$. D uses 256 paired test paths per cohort; E uses 96.}
\label{fig:stage5}
\end{figure*}

How much trajectory variability remains compatible with the required tracking function? Around two illustrative robust controllers, we vary controller parameters while keeping nominal $D$ and $R$ nearly unchanged. Each point in Fig.~\ref{fig:stage5}E represents one such controller variant, tested against its reference using identical disturbance, plant-noise and sensing-noise histories. The resulting plant trajectories $x'$ and $x$ can differ because the controllers respond differently to these shared inputs.

The horizontal axis measures their root mean squared difference relative to the reference's root mean squared deviation from the setpoint, $\sqrt{\langle(x'-x)^2\rangle/\langle x^2\rangle}$. The vertical axes instead show fractional changes in tracking error, $\Delta D/D=(\langle x'^2\rangle-\langle x^2\rangle)/\langle x^2\rangle$, and resource, $\Delta R/R=(R'-R)/R$. Seven variants differ by up to about $0.3$ on the horizontal scale, yet retain nominal $D$ and $R$ within $2\%$ of their respective references and satisfy the robustness requirement through $\phi_{\max}=0.5$ (Supplement Sec.~{S29\,C}). Thus robust regulation still permits different trajectories: preserving error and resource use does not uniquely determine how a controller responds over time.

\section{Discussion}
Theories of biological regulation have developed along separate conceptual trajectories. Optimal control studies how well a variable can be regulated, not how an organism could build the corresponding controller~\cite{Todorov2002}. Molecular studies establish what particular feedback architectures guarantee and what none can achieve~\cite{Briat2016,Lestas2010}; theories of sensing optimize temporal filtering without closing the loop through action~\cite{Becker2015,Tjalma2023,Chalk2018}. The staged comparison undertaken here attempts to join these lines: its reference comes from control theory, its controllers from filters and push--pull responses that describe sensory and signaling pathways~\cite{Chichilnisky2001,Goldbeter1981}, and its constraints, especially noise and delays, from biophysics. In the initial stages and early linear-Gaussian comparisons, the gap between control theory and biophysical reality is often one of form more than performance: within the controllable regime, optimized biophysical controllers recover most of the improvement that LQG permits at the same quadratic resource. In the later stages, we look at phenomena beyond LQG control. 

Apart from the saturation that an actuation limit creates, the form of the response is set largely by what LQG fixes at the outset: what the controller pays for and where its noise enters. If expenditure grows in proportion to activity, the economical controller stays quiet and corrects in strong bouts, and can use mean activity more efficiently than Gaussian LQG control; if strong corrections are disproportionately costly, graded correction is favored. Unreliable actuation imposes such effective prices even when activity is nominally free; the statistics of actuation noise should be informative about what the effective price is. For example, discrete release or synthesis events effectively penalize mean activity, whereas noise with standard deviation proportional to the command, as assumed for motor commands~\cite{Harris1998}, would penalize quadratic resource (Supplement Sec.~{S24}). Action-noise statistics may thus predict the control strategy, a link that a fixed cost function or architecture would hide, and a link that is worthy of further, more detailed study.

Temporal processing shows where regulation parts ways with sensing. As measurements become noisier, optimized filters shift from differencing toward averaging, as efficient coding predicts for early sensory processing~\cite{vanHateren1992,Chalk2018}. In a closed loop, however, a retained feature is useful only if the actuators can still correct what it predicts. A tighter actuation limit lengthens the optimal memory although the disturbance and sensing noise is unchanged, and when a hidden load persists, the controller's own corrective effort becomes worth remembering~\cite{Wolpert1995,Li2023}. Efficient coding became predictive once natural-scene statistics were measured; the statistics of natural disturbances, such as meals or exertion, would play that role here, where we sampled only a few constructed toy examples.

Why are biological controllers more elaborate than their task seems to require? Stages~4 and~5 suggest two answers. Additional operations can improve precision when the plant or disturbance contains structure they exploit. With re-optimization, added structure can also preserve existing precision as the controller's components become unreliable, where a re-optimized simple controller with initially identical actions falls short. This second answer echoes Doyle and colleagues, who attribute layered biological feedback to the demand for robustness with imprecise components~\cite{Csete2002,ElSamad2005}. Yet we charge for action but not for sensing, memory, or adaptation, which consume resources of their own~\cite{Govern2014,Lan2012}: Stage~5 shows what complexity can buy, not what it costs. This, too, suggests an interesting research direction that would price not only activity but also architectural complexity.

Optimized controllers are not unique. Stage~1 admits visibly different filters with nearly the same tracking, and variants of a robust controller follow different trajectories at nearly the same precision and resource, much as neurons maintain function with disparate conductances~\cite{Marder2006}. Conversely, the prompt-plus-delayed environment reveals small differences in filter shape that substantially change evidence and action. These observations are compatible: functional similarity depends on the observations encountered and on how branch responses convert evidence into correction. The exchange of filters and branch responses in Stage~4 shows that their matching matters as well. Ordinary resemblance between filters therefore need not imply equivalent control, just as different filters need not imply different performance.

Precision alone cannot identify a mechanism, and optimization may better be used as a prior that the data can update or refine~\cite{Mlynarski2021}. Informative data are time-resolved records of the regulated variable and both branch activities under designed disturbances, including inputs with the same power spectrum but different temporal ordering. Removing a candidate operation, pharmacologically, genetically, or in layered synthetic circuits~\cite{Hu2022}, is most informative when it abolishes the benefit under the disturbance it is predicted to exploit, rather than impairing regulation generally.

The exact LQG comparison reference for the early stages exists because the plant is linear, the disturbance Gaussian and stationary, noise and opposing actions additive, and the error quadratic; biology honors none of these strictly. Insulin multiplies the rate of glucose clearance~\cite{Cobelli2009}, so the same pull activity removes less as the regulated variable falls. Lasting shifts in demand call for the robust adaptation of integral feedback~\cite{Aoki2019,Filo2022}, with limits and fluctuation penalties of its own~\cite{Olsman2019,Kell2023}. Outside the linear-Gaussian setting, the comparison controllers need not furnish a performance bound. Relations between regulatory performance and the information transmitted between sensing and actuation~\cite{Lestas2010,Das2026,Tkacik2026AIF}, and theories that treat memory as a limited resource~\cite{Tottori2025}, suggest how a more general reference might be rebuilt.

A consequential idealization is that the controller stands alone and that we, not the organism, re-optimize it. Since a mismatched controller can regulate worse than none, an organism must tolerate variation by design, as in Stage~5, or keep its controllers matched as plant and environment change. Slower loops can do the latter by acting on the controller instead of the regulated variable, as proposed for the adjustment of insulin-secreting cell mass to insulin sensitivity~\cite{Karin2016}. Other pathways act before a deviation develops or change what is defended: vagal signals in rats trigger insulin secretion before nutrients are appreciably absorbed~\cite{Berthoud1990}, and in the allostatic view the brain anticipates demand and shifts the defended level~\cite{Sterling2012}. Layered architectures combining fast, inaccurate with slow, accurate loops~\cite{Nakahira2021} are the setting for optimizing such supervision together with the fast loop.

Optimizing a specified biological function offers a way to organize the large space of possible mechanisms~\cite{Zoller2022,Bruckner2026}. This approach has explained features of developmental patterning~\cite{Sokolowski2025,Bruckner2024,Friedman2026}, chromatin-mediated regulation~\cite{Perkins2025}, and stochastic transcriptional dynamics~\cite{Zoller2026}. Here we applied the same approach to homeostatic regulation, a paradigmatic example of a feedback system.

\section*{Code availability}
Python code to reproduce all results and figures in this paper is available at GitLab~\cite{code}.

\begin{acknowledgments}
GT thanks Krishnan Iyer, Tetiana Rabiichuk, Marjan Slak Rupnik, Natalia Ruzickova, Tereza Zuzkinova, and Alex Chen Yi Zhang for stimulating discussions, and  acknowledges the hospitality of the Kobayashi group during sabbatical stay at the University of Tokyo. This work was supported in part by ``Understanding pancreas biology with AI/ML'' (LS23-026) grant from WWTF foundation (Vienna, Austria).
Literature synthesis, numerical analysis, and manuscript preparation were assisted by Claude (Anthropic) and Codex (OpenAI).
\end{acknowledgments}


\begin{thebibliography}{99}
\bibitem{Das2026} A. Das and P. R. ten Wolde, \emph{Navigation driven by bidirectional information transmission between sensing and actuation}, \href{https://arxiv.org/abs/2607.26798}{arXiv:2607.26798} (2026).
\bibitem{Tkacik2026AIF} G. Tka\v{c}ik, P. Gagrani, and M. Khammash, \emph{Information-theoretic bounds and costs of antithetic control}, \href{https://arxiv.org/abs/2611.40524}{arXiv:2611.40524} (2026).
\bibitem{Li2023} J. S. Li, A. A. Sarma, T. J. Sejnowski, and J. C. Doyle, Proc. Natl. Acad. Sci. USA \textbf{120}, e2300445120 (2023), \href{https://doi.org/10.1073/pnas.2300445120}{doi:10.1073/pnas.2300445120}.
\bibitem{Nakahira2021} Y. Nakahira, Q. Liu, T. J. Sejnowski, and J. C. Doyle, Proc. Natl. Acad. Sci. USA \textbf{118}, e1916367118 (2021), \href{https://doi.org/10.1073/pnas.1916367118}{doi:10.1073/pnas.1916367118}.
\bibitem{Tjalma2023} A. J. Tjalma, V. Galstyan, J. Goedhart, L. Slim, N. B. Becker, and P. R. ten Wolde, Proc. Natl. Acad. Sci. USA \textbf{120}, e2303078120 (2023), \href{https://doi.org/10.1073/pnas.2303078120}{doi:10.1073/pnas.2303078120}.
\bibitem{Berthoud1990} H. R. Berthoud and T. L. Powley, Am. J. Physiol. \textbf{258}, R523--R530 (1990), \href{https://doi.org/10.1152/ajpregu.1990.258.2.R523}{doi:10.1152/ajpregu.1990.258.2.R523}.
\bibitem{Hu2022} C. Y. Hu and R. M. Murray, Nat. Commun. \textbf{13}, 5393 (2022), \href{https://doi.org/10.1038/s41467-022-33058-6}{doi:10.1038/s41467-022-33058-6}.
\bibitem{Friedman2026} L. Friedman, G. Tka\v{c}ik, T. Gregor, and P. Fran\c{c}ois, \emph{From the possible to the optimal: differentiable optimization of gene regulatory networks}, \href{https://arxiv.org/abs/2611.20172}{arXiv:2611.20172} (2026).
\bibitem{Bruckner2026} D. B. Br\"uckner and G. Tka\v{c}ik, PRX Life \textbf{4}, 017001 (2026), \href{https://doi.org/10.1103/fdcf-dkws}{doi:10.1103/fdcf-dkws}.
\bibitem{Sokolowski2025} T. R. Sokolowski, T. Gregor, W. Bialek, and G. Tka\v{c}ik, Proc. Natl. Acad. Sci. USA \textbf{122}, e2402925121 (2025), \href{https://doi.org/10.1073/pnas.2402925121}{doi:10.1073/pnas.2402925121}.
\bibitem{Bruckner2024} D. B. Br\"uckner and G. Tka\v{c}ik, Proc. Natl. Acad. Sci. USA \textbf{121}, e2322326121 (2024), \href{https://doi.org/10.1073/pnas.2322326121}{doi:10.1073/pnas.2322326121}.
\bibitem{Perkins2025} M. L. Perkins, J. Crocker, and G. Tka\v{c}ik, Proc. Natl. Acad. Sci. USA \textbf{122}, e2411887121 (2025), \href{https://doi.org/10.1073/pnas.2411887121}{doi:10.1073/pnas.2411887121}.
\bibitem{Zoller2022} B. Zoller, T. Gregor, and G. Tka\v{c}ik, Curr. Opin. Syst. Biol. \textbf{31}, 100435 (2022), \href{https://doi.org/10.1016/j.coisb.2022.100435}{doi:10.1016/j.coisb.2022.100435}.
\bibitem{Zoller2026} B. Zoller, A. B\'enichou, T. Gregor, and G. Tka\v{c}ik, Proc. Natl. Acad. Sci. USA \textbf{123}, e2524855123 (2026), \href{https://doi.org/10.1073/pnas.2524855123}{doi:10.1073/pnas.2524855123}.
\bibitem{Goldbeter1981} A. Goldbeter and D. E. Koshland, Jr., Proc. Natl. Acad. Sci. USA \textbf{78}, 6840--6844 (1981), \href{https://doi.org/10.1073/pnas.78.11.6840}{doi:10.1073/pnas.78.11.6840}.
\bibitem{Rizza1979} R. A. Rizza, P. E. Cryer, and J. E. Gerich, J. Clin. Invest. \textbf{64}, 62--71 (1979), \href{https://doi.org/10.1172/JCI109464}{doi:10.1172/JCI109464}.
\bibitem{Lewis2014} J. E. Lewis, K. M. Gilmour, M. J. Moorhead, S. F. Perry, and M. R. Markham, J. Neurosci. \textbf{34}, 197--201 (2014), \href{https://doi.org/10.1523/JNEUROSCI.3180-13.2014}{doi:10.1523/JNEUROSCI.3180-13.2014}.
\bibitem{Cerretelli1976} P. Cerretelli, A. Veicsteinas, M. Fumagalli, and L. Dell'Orto, J. Appl. Physiol. \textbf{41}, 136--141 (1976), \href{https://doi.org/10.1152/jappl.1976.41.2.136}{doi:10.1152/jappl.1976.41.2.136}.
\bibitem{Kleinman1969} D. L. Kleinman, IEEE Trans. Autom. Control \textbf{14}, 524--527 (1969), \href{https://doi.org/10.1109/TAC.1969.1099242}{doi:10.1109/TAC.1969.1099242}.
\bibitem{Gillespie2007} D. T. Gillespie, Annu. Rev. Phys. Chem. \textbf{58}, 35--55 (2007), \href{https://doi.org/10.1146/annurev.physchem.58.032806.104637}{doi:10.1146/annurev.physchem.58.032806.104637}.
\bibitem{Harris1998} C. M. Harris and D. M. Wolpert, Nature \textbf{394}, 780--784 (1998), \href{https://doi.org/10.1038/29528}{doi:10.1038/29528}.
\bibitem{Nagahara2016} M. Nagahara, D. E. Quevedo, and D. Ne\v{s}i\'c, IEEE Trans. Autom. Control \textbf{61}, 735--747 (2016), \href{https://doi.org/10.1109/TAC.2015.2452831}{doi:10.1109/TAC.2015.2452831}.
\bibitem{Mlynarski2021} W. M{\l}ynarski, M. Hled{\'i}k, T. R. Sokolowski, and G. Tka\v{c}ik, Neuron \textbf{109}, 1227--1241.e5 (2021), \href{https://doi.org/10.1016/j.neuron.2021.01.020}{doi:10.1016/j.neuron.2021.01.020}.
\bibitem{Lestas2010} I. Lestas, G. Vinnicombe, and J. Paulsson, Nature \textbf{467}, 174 (2010), \href{https://doi.org/10.1038/nature09333}{doi:10.1038/nature09333}.
\bibitem{Briat2016} C. Briat, A. Gupta, and M. Khammash, Cell Syst. \textbf{2}, 15 (2016), \href{https://doi.org/10.1016/j.cels.2016.01.004}{doi:10.1016/j.cels.2016.01.004}.
\bibitem{Aoki2019} S. K. Aoki et al., Nature \textbf{570}, 533 (2019), \href{https://doi.org/10.1038/s41586-019-1321-1}{doi:10.1038/s41586-019-1321-1}.
\bibitem{Filo2022} M. Filo, S. Kumar, and M. Khammash, Nat. Commun. \textbf{13}, 2119 (2022), \href{https://doi.org/10.1038/s41467-022-29640-7}{doi:10.1038/s41467-022-29640-7}.
\bibitem{Todorov2002} E. Todorov and M. I. Jordan, Nat. Neurosci. \textbf{5}, 1226 (2002), \href{https://doi.org/10.1038/nn963}{doi:10.1038/nn963}.
\bibitem{Hinczewski2014} M. Hinczewski and D. Thirumalai, Phys. Rev. X \textbf{4}, 041017 (2014), \href{https://doi.org/10.1103/PhysRevX.4.041017}{doi:10.1103/PhysRevX.4.041017}.
\bibitem{Hinczewski2016} M. Hinczewski and D. Thirumalai, J. Phys. Chem. B \textbf{120}, 6166 (2016), \href{https://doi.org/10.1021/acs.jpcb.6b02093}{doi:10.1021/acs.jpcb.6b02093}.
\bibitem{Chalk2018} M. Chalk, O. Marre, and G. Tka\v{c}ik, Proc. Natl. Acad. Sci. USA \textbf{115}, 186 (2018), \href{https://doi.org/10.1073/pnas.1711114115}{doi:10.1073/pnas.1711114115}.
\bibitem{Becker2015} N. B. Becker, A. Mugler, and P. R. ten Wolde, Phys. Rev. Lett. \textbf{115}, 258103 (2015), \href{https://doi.org/10.1103/PhysRevLett.115.258103}{doi:10.1103/PhysRevLett.115.258103}.
\bibitem{Malaguti2021} G. Malaguti and P. R. ten Wolde, eLife \textbf{10}, e62574 (2021), \href{https://doi.org/10.7554/eLife.62574}{doi:10.7554/eLife.62574}.
\bibitem{Poulton2023} J. Poulton, A. Tjalma, L. Slim, and P. R. ten Wolde, \emph{Predicting a noisy signal: the costs and benefits of time averaging as a noise mitigation strategy}, \href{https://arxiv.org/abs/2307.03006}{arXiv:2307.03006} (2023).
\bibitem{Chichilnisky2001} E. J. Chichilnisky, Network \textbf{12}, 199 (2001), \href{https://pubmed.ncbi.nlm.nih.gov/11405422/}{PubMed:11405422}.
\bibitem{KalmanBucy1961} R. E. Kalman and R. S. Bucy, J. Basic Eng. \textbf{83}, 95 (1961).
\bibitem{Astrom2008} K. J. \r{A}str\"om and R. M. Murray, \emph{Feedback Systems: An Introduction for Scientists and Engineers} (Princeton University Press, 2008).
\bibitem{Turrigiano1998} G. G. Turrigiano, K. R. Leslie, N. S. Desai, L. C. Rutherford, and S. B. Nelson, Nature \textbf{391}, 892 (1998), \href{https://doi.org/10.1038/36103}{doi:10.1038/36103}.
\bibitem{Cobelli2009} C. Cobelli, C. Dalla Man, G. Sparacino, L. Magni, G. De Nicolao, and B. P. Kovatchev, IEEE Rev. Biomed. Eng. \textbf{2}, 54 (2009), \href{https://pubmed.ncbi.nlm.nih.gov/20936056/}{PubMed:20936056}.
\bibitem{Peterka2002} R. J. Peterka, J. Neurophysiol. \textbf{88}, 1097 (2002), \href{https://doi.org/10.1152/jn.2002.88.3.1097}{doi:10.1152/jn.2002.88.3.1097}.
\bibitem{Whitehead2022} S. C. Whitehead et al., Sci. Adv. \textbf{8}, eabo7461 (2022), \href{https://doi.org/10.1126/sciadv.abo7461}{doi:10.1126/sciadv.abo7461}.
\bibitem{ElSamad2002} H. El-Samad, J. P. Goff, and M. Khammash, J. Theor. Biol. \textbf{214}, 17 (2002), \href{https://doi.org/10.1006/jtbi.2001.2422}{doi:10.1006/jtbi.2001.2422}.
\bibitem{Lander2009} A. D. Lander, K. K. Gokoffski, F. Y. M. Wan, Q. Nie, and A. L. Calof, PLoS Biol. \textbf{7}, e1000015 (2009), \href{https://doi.org/10.1371/journal.pbio.1000015}{doi:10.1371/journal.pbio.1000015}.
\bibitem{Cushing1976} J. M. Cushing, J. Math. Biol. \textbf{3}, 369 (1976), \href{https://math.arizona.edu/~cushing/PredatorPreyInteractionsWithTimeDelays%20JMB76.pdf}{primary PDF}.
\bibitem{Pillow2005} J. W. Pillow, L. Paninski, V. J. Uzzell, E. P. Simoncelli, and E. J. Chichilnisky, J. Neurosci. \textbf{25}, 11003--11013 (2005), \href{https://doi.org/10.1523/JNEUROSCI.3305-05.2005}{doi:10.1523/JNEUROSCI.3305-05.2005}.
\bibitem{Tsodyks1997} M. V. Tsodyks and H. Markram, Proc. Natl. Acad. Sci. USA \textbf{94}, 719--723 (1997), \href{https://doi.org/10.1073/pnas.94.2.719}{doi:10.1073/pnas.94.2.719}.
\bibitem{Yi2000} T.-M. Yi, Y. Huang, M. I. Simon, and J. Doyle, Proc. Natl. Acad. Sci. USA \textbf{97}, 4649--4653 (2000), \href{https://doi.org/10.1073/pnas.97.9.4649}{doi:10.1073/pnas.97.9.4649}.
\bibitem{Gutenkunst2007} R. N. Gutenkunst, J. J. Waterfall, F. P. Casey, K. S. Brown, C. R. Myers, and J. P. Sethna, PLoS Comput. Biol. \textbf{3}, e189 (2007), \href{https://doi.org/10.1371/journal.pcbi.0030189}{doi:10.1371/journal.pcbi.0030189}.
\bibitem{Iyer2023} K. S. Iyer, C. Prabhakara, S. Mayor, and M. Rao, eLife \textbf{12}, e79257 (2023), \href{https://doi.org/10.7554/eLife.79257}{doi:10.7554/eLife.79257}.
\bibitem{Bauer2025} M. Bauer et al., Optimization and variability can coexist, \href{https://arxiv.org/abs/2505.23398}{arXiv:2505.23398} (2025).
\bibitem{Churchland2010} M. M. Churchland et al., Nat. Neurosci. \textbf{13}, 369--378 (2010), \href{https://doi.org/10.1038/nn.2501}{doi:10.1038/nn.2501}.
\bibitem{Rajan2010} K. Rajan, L. F. Abbott, and H. Sompolinsky, Phys. Rev. E \textbf{82}, 011903 (2010), \href{https://doi.org/10.1103/PhysRevE.82.011903}{doi:10.1103/PhysRevE.82.011903}.
\bibitem{Wolpert1995} D. M. Wolpert, Z. Ghahramani, and M. I. Jordan, Science \textbf{269}, 1880--1882 (1995), \href{https://doi.org/10.1126/science.7569931}{doi:10.1126/science.7569931}.
\bibitem{vanHateren1992} J. H. van Hateren, Biol. Cybern. \textbf{68}, 23--29 (1992), \href{https://doi.org/10.1007/BF00203134}{doi:10.1007/BF00203134}.
\bibitem{Csete2002} M. E. Csete and J. C. Doyle, Science \textbf{295}, 1664--1669 (2002), \href{https://doi.org/10.1126/science.1069981}{doi:10.1126/science.1069981}.
\bibitem{ElSamad2005} H. El-Samad, H. Kurata, J. C. Doyle, C. A. Gross, and M. Khammash, Proc. Natl. Acad. Sci. USA \textbf{102}, 2736--2741 (2005), \href{https://doi.org/10.1073/pnas.0403510102}{doi:10.1073/pnas.0403510102}.
\bibitem{Marder2006} E. Marder and J.-M. Goaillard, Nat. Rev. Neurosci. \textbf{7}, 563--574 (2006), \href{https://doi.org/10.1038/nrn1949}{doi:10.1038/nrn1949}.
\bibitem{Karin2016} O. Karin, A. Swisa, B. Glaser, Y. Dor, and U. Alon, Mol. Syst. Biol. \textbf{12}, 886 (2016), \href{https://doi.org/10.15252/msb.20167216}{doi:10.15252/msb.20167216}.
\bibitem{Sterling2012} P. Sterling, Physiol. Behav. \textbf{106}, 5--15 (2012), \href{https://doi.org/10.1016/j.physbeh.2011.06.004}{doi:10.1016/j.physbeh.2011.06.004}.
\bibitem{Olsman2019} N. Olsman, A.-A. Baetica, F. Xiao, Y. P. Leong, R. M. Murray, and J. C. Doyle, Cell Syst. \textbf{9}, 49--63.e16 (2019), \href{https://doi.org/10.1016/j.cels.2019.06.001}{doi:10.1016/j.cels.2019.06.001}.
\bibitem{Kell2023} B. Kell, R. Ripsman, and A. Hilfinger, Proc. Natl. Acad. Sci. USA \textbf{120}, e2302016120 (2023), \href{https://doi.org/10.1073/pnas.2302016120}{doi:10.1073/pnas.2302016120}.
\bibitem{Govern2014} C. C. Govern and P. R. ten Wolde, Proc. Natl. Acad. Sci. USA \textbf{111}, 17486--17491 (2014), \href{https://doi.org/10.1073/pnas.1411524111}{doi:10.1073/pnas.1411524111}.
\bibitem{Lan2012} G. Lan, P. Sartori, S. Neumann, V. Sourjik, and Y. Tu, Nat. Phys. \textbf{8}, 422--428 (2012), \href{https://doi.org/10.1038/nphys2276}{doi:10.1038/nphys2276}.
\bibitem{Tottori2025} T. Tottori and T. J. Kobayashi, Phys. Rev. Research \textbf{7}, 043048 (2025), \href{https://doi.org/10.1103/gvl6-cvby}{doi:10.1103/gvl6-cvby}.
\bibitem{code}
Tka\v{c}ik G, \emph{bio-control-release} GitLab repository, 2026. \url{https://gitlab.com/infoprocbio/bio-control-release}
[Accessed: Dec. 7, 2026].
\end{thebibliography}
\end{document}